\documentclass[a4paper,11pt]{article}
\usepackage{jheppub}
\usepackage{amsmath,amssymb,mathtools,booktabs,microtype}
\usepackage[T1]{fontenc}
\usepackage{lmodern}
\usepackage[noabbrev,nameinlink]{cleveref}
\makeatletter
\let\@fpheader\@empty
\makeatother
\allowdisplaybreaks
\newcommand{\vac}{|\Omega\rangle}
\hypersetup{pdftitle={Moving the logarithmic wall of AdS-Rindler reconstruction with stress-tensor dressing},pdfauthor={Luong Minh Doan, Tuan Ngoc Do}}
\title{Moving the logarithmic wall of AdS-Rindler reconstruction with stress-tensor dressing}
\author[a]{Luong Minh Doan}
\author[b,1]{and Tuan Ngoc Do\note{Corresponding author.}}
\affiliation[a]{B0Labs, Ha Noi, Vietnam}
\affiliation[b]{Phenikaa University, Ha Noi, Vietnam}
\emailAdd{tuan.dongoc@phenikaa-uni.edu.vn}
\abstract{An evanescent mode near the horizon of an AdS-Rindler wedge leaves an exponentially small imprint on the boundary, and its linear reconstruction breaks down at a depth logarithmic in $N$. We determine how far this wall moves when the reconstructed operator is dressed with the stress tensor of the same boundary region. In a holographic CFT$_2$ with central charge $c\sim N^2$, the Virasoro Ward identity fixes how a boundary graviton distinguishes the wedge operator from a representative on the boundary light cones. Gravitons of fixed energy meet no logarithmic wall. A graviton whose energy grows with the depth supplies the missing chiral momentum and exposes the full tunnelling factor. We construct two successive dressings that cancel this response. For a scalar of dimension two, the graviton wall moves from $(2/\pi)\ln N$ to $(4/\pi)\ln N$ and then $(6/\pi)\ln N$. Soft gravitons emitted by the dressing set the remaining error. Explicit amplitudes in a free-current model show three well-separated walls at $c=10^6$. Scalar probes with a cubic coupling keep their original wall.}
\begin{document}
\maketitle

\section{Introduction}\label{s1}

A boundary region of a holographic CFT encodes its entanglement wedge \cite{r1,r2,r3,r4,r5,r6,r7}. In the quantum error-correcting interpretation, representatives supported on different regions agree on common low-energy states \cite{r3,r4}. For an interval in the vacuum the Hamilton--Kabat--Lifschytz--Lowe (HKLL) formula gives an explicit linear representative in the boundary diamond $D(A)$ at $N=\infty$ \cite{r2}. The same formula meets a logarithmic wall at finite $N$. Terashima found the following leading exponential dependence for a three-point matrix element at separated insertions in AdS$_3$ (section 3 of ref.~\cite{r8}),
\begin{equation}
\langle\mathcal O\,\phi^{R}_{\omega,\lambda}\,\mathcal O\rangle\;\sim\;\frac{1}{N}\,e^{\frac{\pi}{2}(|\lambda|-\omega)} ,
\label{e1.1}
\end{equation}
where $\omega$ is the boost frequency and $\lambda$ the momentum along the horizon. Here $\sim$ retains only the leading exponential in $|\lambda|-\omega$. Suppression by $1/N$ is lost at $|\lambda|-\omega\simeq(2/\pi)\ln N$, far below a Planckian momentum scale. The wall is a finite-$N$ effect of the cubic interaction. It appears already around the AdS$_3$ vacuum, in the standard formula built from free-field modes, and limits what this formula recovers at finite $N$, a problem at the centre of recent tests of subregion duality \cite{r9,r10,r11,r12}.

The boundary stress tensor is a probe common to every holographic CFT. It couples to all operators with a strength set by the Virasoro algebra, so a boundary graviton tests a reconstruction even when the scalar cubic coupling vanishes. This raises two questions. At what depth does a boundary energy measurement reveal which region was used to prepare a deep mode? How far do the first two orders of a stress-tensor dressing on the same region push that depth? In two boundary dimensions the Ward identity fixes the response, and we answer both questions at finite central charge for an explicit pair of representatives.

\begin{figure}[htbp]
\centering
\includegraphics{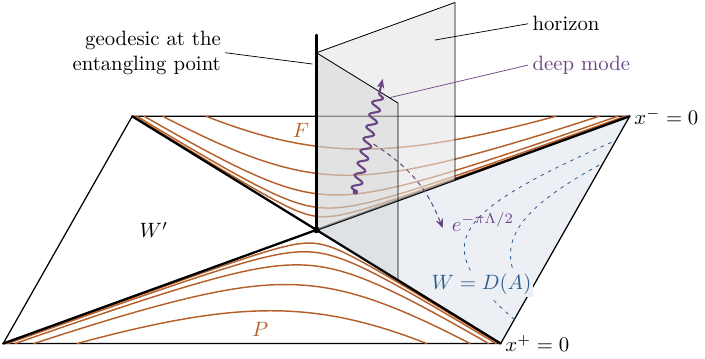}
\caption{A bulk mode of depth $\Lambda$ \eqref{e2.9} above the boundary plane. It crosses the wedge between the horizon sheets (wavy arrow) and tunnels to $W$ with amplitude $e^{-\pi\Lambda/2}$ (dashed arrow). On the light cones $F$ and $P$ its weight is algebraic (solid wavefronts).}\label{fig:modes}
\end{figure}

The modes in \eqref{e1.1} are evanescent. A barrier separates them from the AdS boundary and their imprint on the right diamond is exponentially small \cite{r25,r26,r27,r28}. In geometric optics the corresponding rays cross the wedge from horizon to horizon without reaching $D(A)$ \cite{r30}. Reversing one light-cone coordinate reverses the sign of one chiral frequency, giving the same mode propagating spectral weight. Analytic continuation between the quadrants \cite{r31}, the phases used to move a precursor between wedges \cite{r32}, and the four-quadrant profile of a wedge oscillator \cite{r33} provide the necessary free-field data. Inverting those relations gives a two-cone representative with coefficients polynomial in depth (\cref{fig:modes}). This cone representative serves as our reference.

\textbf{Main results.} The linear wedge and cone representatives create the same state from the vacuum at every central charge. We dress both with the stress tensor to first and second order, keep each on its own region, and let $D^{(n)}$ be their difference after $n$ dressings. Take a scalar of dimension two in a wave packet at depth $\Lambda=\lambda-\omega=2B>0$, and act on normalized one-graviton states whose frequencies run from a fixed positive value up to $B+O(1)$. As $B\to\infty$ with $B=O(\ln c)$ we find
\begin{equation}
\big\|D^{(0)}\big\|\asymp\frac{e^{\pi B}}{\sqrt c\,B},\qquad
\big\|D^{(1)}\big\|\asymp\frac{e^{\pi B}}{c},\qquad
\big\|D^{(2)}\big\|\asymp\frac{B\,e^{\pi B}}{c^{3/2}},
\label{eq:summary}
\end{equation}
where $\asymp$ denotes upper and lower bounds with constants independent of $B$ and $c$. The error reaches order one at $\Lambda\simeq\ln c/\pi$, $2\ln c/\pi$ and $3\ln c/\pi$. For $c\sim N^2$ each stress insertion moves the graviton wall by a further $(2/\pi)\ln N$. The Hermitian operators obey the same rates, the third for $B\ge a_1\ln c$ with any fixed $a_1>1/(6\pi)$. This range contains all three walls when $a_1<1/(2\pi)$. The first two rates are derived in \cref{s5.4} and the third in \cref{s5.6}.

\textbf{Mechanism.} On a state with a complementary-wedge mirror, the difference of the two representatives is a commutator, which the conformal Ward identity evaluates on a single stress excitation. A graviton of frequency $s$ can supply at most $s$ units of the scalar's missing chiral momentum $B$, which gives the exponential $e^{\pi\min(s,B)}$. A detector of fixed energy therefore sees no logarithmic wall. The first dressing divides the scalar Ward vertex by the central term of the stress algebra. It screens the response of the wedge operator to gravitons in the band and leaves its boost charge unchanged. At second order the two absorption orders are compatible once the first dressing also screens the sum of their frequencies, as the Jacobi identity requires. In the remaining error a hard graviton comes in, and the scalar leaves with one soft graviton after the first dressing and with two after the second. Resolving these soft gravitons gives the lower bounds on the dressed rates in \eqref{eq:summary}.

\textbf{Relation to other approaches.} Local bulk perturbation theory gives corrections to a bare reconstruction \cite{r13,r14,r16,r17,r18}. Large-$N$ subregion algebras identify which regions are encoded \cite{r63}. Recovery channels \cite{r7}, non-isometric codes \cite{r22}, estimates based on effective area \cite{r20} and the bilocal correction from twirled Petz recovery \cite{r24} approach reconstruction through quantum information. Our calculation adds a momentum-resolved measure of the error for two explicit operators, at a momentum that grows with $N$. Reference~\cite{r9} argues that the stress tensor obstructs a reconstruction shared by several regions. Here we compute its size, the depth where it reaches order one, and how much each dressing reduces it.

The graviton and scalar channels have separate walls. For $C_{\mathcal{OOO}}\ne0$ stress dressing leaves the $1/N$ scalar response in \eqref{e1.1} untouched, and its wall stays at $(2/\pi)\ln N$. Reference~\cite{r8} argues that this growth persists when multi-trace terms are included within the perturbative $1/N$ expansion.

\Cref{s2,s3} fix the modes and construct the cone representative. \Cref{s4} expresses the reconstruction error as a commutator and bounds it for scalar probes. \Cref{s5} derives the graviton response, the two dressings and their packet norms. \Cref{s6} compares the scalar channel, tests the rates numerically in a free-current model, and computes the wall depths for central charges from $10^6$ to $10^{16}$. \Cref{s7} collects the thresholds and states a conjecture for higher orders, and \cref{s8} concludes.

\section{AdS-Rindler modes and boundary probes}\label{s2}

\subsection{\texorpdfstring{Boundary CFT and large-$N$ counting}{Boundary CFT and large-N counting}}\label{s2.1}

We consider a unitary holographic CFT on the Minkowski plane with vacuum $\vac$ and $c\sim N^2$ \cite{r1,r15,r34}. In AdS$_3$ gravity with radius $\ell_{\rm AdS}$ and Newton constant $G_N$, $c=3\ell_{\rm AdS}/(2G_N)$ \cite{r35}, so a large central charge means weak bulk gravity. We set $\ell_{\rm AdS}=1$ and use $x^\pm=t\pm x$, with $ds^2=-dx^+dx^-$. The spectrum contains a Hermitian scalar single-trace Virasoro primary $\mathcal O$ of weights $(h,h)$, $h=\Delta/2>0$, normalized so that
\begin{equation}
\langle \mathcal O(x)\mathcal O(0)\rangle=\big[-(x^+-i\epsilon)(x^--i\epsilon)\big]^{-\Delta},\qquad C_{\mathcal{OOO}}=O(N^{-1}),
\label{e2.1}
\end{equation}
where $C_{\mathcal{OOO}}$ is the cubic coefficient of $\mathcal O$. The right-moving stress tensor $T(x^-)$ has two-point function $c/[2(x^-)^4]$. Its charge $L_\xi=\frac{1}{2\pi}\int dx^-\,\xi\,T$ moves $x^-$ by the vector field $\xi(x^-)\partial_-$ and acts on primaries as (the Lorentzian form of eqs.~(3.8)--(3.10) of ref.~\cite{r36})
\begin{equation}
i[L_\xi,\mathcal O]=(\xi\,\partial_-+h\,\xi')\,\mathcal O ,
\label{e2.2}
\end{equation}
with a prime for the derivative. Equation \eqref{e2.2} and the Virasoro algebra are the only dynamical input of \cref{s5}.

For scalar probes we also use large-$N$ counting: each further quantum in a connected correlator $\langle\cdots\rangle_{\rm conn}$ costs one power of the bulk coupling $1/N$ \cite{r15,r34}. For $\mathcal O(g)=\int d^2x\,g\,\mathcal O$, with $g_i$ smooth and rapidly decaying, we assume
\begin{equation}
\big|\langle\mathcal O(g_1)\cdots\mathcal O(g_n)\rangle_{\rm conn}\big|\;\le\;C_n\,N^{2-n}\prod_{i=1}^n\|g_i\| ,
\label{e2.3}
\end{equation}
where the norm $\|g\|$ is independent of $N$ and involves finitely many derivatives and moments. For $n=2,3$ the $N$ dependence follows from conformal symmetry. In \cref{s4.3} we use \eqref{e2.3} for packets in the logarithmic coordinates \eqref{e2.4}, which resolve the horizon. There we take $\|g\|$ to grow polynomially with the packet momentum once the explicit thermal factors are removed.

The D1--D5 CFT at its symmetric-orbifold point $\mathrm{Sym}^M(T^4)$, with $c=6M$ and $N=\sqrt M$ \cite{r42}, provides an example. Let $\mathcal O_M=M^{-1/2}\sum_io_i$ be the sum of one primary $o$ over the $M$ copies. Its connected correlators are $M^{1-n/2}$ times those of a single copy, which is \eqref{e2.3}. With level-one $SU(2)$ R-currents $j^a_{L,R}$ of two-point coefficient $\delta^{ab}/2$, the choice $o=\frac{2}{\sqrt3}\sum_aj^a_Lj^a_R$ has $\Delta=2$ and $|C_{\mathcal{OOO}}|=4/\sqrt{3M}$. The extra chiral currents of this model require dressings of their own.

The region is the half-line $A=\{t=0,\,x>0\}$, whose Ryu--Takayanagi surface is the bulk geodesic above the entangling point \cite{r44}. Its domain of dependence is the right wedge $W\equiv D(A)=\{x^+>0,\ x^-<0\}$, and that of its complement is the left wedge $W'\equiv D(\bar A)=\{x^+<0,\ x^->0\}$. The remaining two quadrants are the future and past light cones of the entangling point, $F=\{x^\pm>0\}$ and $P=\{x^\pm<0\}$.

\subsection{Mode amplitudes in the four boundary quadrants}\label{s2.2}

The chiral dilations $\mathcal K_u$ and $\mathcal K_v$ generate $x^+\to e^{\theta}x^+$ and $x^-\to e^{-\theta}x^-$. Both annihilate the vacuum and preserve each quadrant. Their sum $\mathcal K=\mathcal K_u+\mathcal K_v$ is the boost and their difference is the dilatation. On each quadrant we use coordinates in which they act as translations,
\begin{equation}
W:\ (e^{u},-e^{-v}),\qquad F:\ (e^{u},e^{-v}),\qquad P:\ (-e^{u},-e^{-v}),\qquad W':\ (-e^{u},e^{-v}),
\label{e2.4}
\end{equation}
for $(x^+,x^-)$, and the rescaled field $\mathcal O^{\Sigma}(u,v)=|x^+x^-|^{h}\mathcal O(x)$, where $\Sigma\in\{W,F,P,W'\}$ labels the quadrant. On $W$, $t_R=(u+v)/2$ is Rindler time, in which the vacuum is thermal at inverse temperature $2\pi$ \cite{r45,r46}, and $(u-v)/2$ is the coordinate along the horizon, so $\omega$ and $\lambda$ below label the AdS-Rindler modes as in ref.~\cite{r8}. The mode operators, with the constant $Z_\Delta=\Gamma(\Delta)/(2\sqrt{2}\,\pi)$, are
\begin{equation}
\begin{aligned}
&\mathcal O^{\Sigma}_k=Z_\Delta\!\int du\,dv\;e^{-i(p_uu+p_vv)}\,\mathcal O^{\Sigma}(u,v),\\
&k=(p_u,p_v),\qquad \omega=p_u+p_v,\qquad \lambda=p_u-p_v .
\end{aligned}
\label{e2.5}
\end{equation}

In $W$ the two-point function \eqref{e2.1} is a product of two chiral thermal correlators, $[2i\sinh\tfrac{u-i\epsilon}{2}]^{-\Delta}[2i\sinh\tfrac{v-i\epsilon}{2}]^{-\Delta}$. Each factor, transformed with $e^{ipu}$ and multiplied by one $Z_\Delta$, gives the chiral thermal weight
\begin{equation}
\mu(p)=\frac{e^{\pi p}\,\big|\Gamma\!\big(h+ip\big)\big|^{2}}{2\sqrt2\,\pi},\qquad \mu(-p)=e^{-2\pi p}\mu(p).
\label{e2.6}
\end{equation}
The second relation is detailed balance at the Unruh temperature: the thermal bath of the vacuum supplies a frequency $p$ with probability $e^{-2\pi p}$ relative to its emission. This single Boltzmann factor is the origin of every exponential below. With this normalization the wedge density in \eqref{e3.1} equals the squared radial normalization $N_{\omega,\lambda}^2$ of eq.~(2.14) of ref.~\cite{r8}, since $|\Gamma(i\omega)|^2=\pi/(\omega\sinh\pi\omega)$.

We call the states $\mathcal O(g)\vac$ created by one insertion one-particle states. At $N=\infty$ they contain a single scalar quantum in the bulk. The two-point function fixes them, so they are the same for every $N$. For each $k$ there is one such state $|k\rangle$, normalized to $\langle k|k'\rangle=(2\pi)^2\delta^2(k-k')$. A mode operator in any quadrant creates this same state with its own amplitude, $\mathcal O^{\Sigma}_k\vac=\gamma_{\Sigma}(k)|k\rangle$. Fourier transforming the powers of $x^\pm$ gives, up to a factor $G(k)\propto\Gamma(h-ip_u)\Gamma(h+ip_v)$ common to all quadrants,
\begin{equation}
\gamma_{W}=G\,z_\omega,\qquad \gamma_{F}=G\,z_\lambda,\qquad \gamma_{P}=G\,z_\lambda^{-1},\qquad z_\omega=e^{\pi\omega/2},\quad z_\lambda=e^{\pi\lambda/2+i\pi h},
\label{e2.7}
\end{equation}
and $\gamma_{\Sigma}^*(-k)=G(k)\,(z_\omega^{-1},z_\lambda^{-1},z_\lambda)$ for $\Sigma=(W,F,P)$. In moduli, $|\gamma_{W}|^2=\mu(p_u)\mu(p_v)$, $|\gamma_{F}|^2=\mu(p_u)\mu(-p_v)$ and $|\gamma_{P}|^2=\mu(-p_u)\mu(p_v)$. The wedge is thermal in both chiral frequencies; the future cone differs by the sign of the right-moving one. Equation \eqref{e2.7} holds at every $N$. Its phases have counterparts in eqs.~(3.10)--(3.12) of ref.~\cite{r32}, and eqs.~(E4) and (E5) of ref.~\cite{r33} give the free-field profiles in $F$ and $P$. The spectral density of a quadrant is emission minus absorption,
\begin{equation}
\rho_\Sigma(k)=|\gamma_{\Sigma}(k)|^2-|\gamma_{\Sigma}(-k)|^2 .
\label{e2.8}
\end{equation}

\subsection{Amplification of evanescent modes in HKLL reconstruction}\label{s2.3}

The bulk dual contains a scalar field in AdS$_3$, and the wedge of $A$ is the AdS$_3$-Rindler wedge, whose normal modes are labelled by the same $k$ with $\omega>0$ \cite{r2,r25,r30}. Modes with $|\lambda|<\omega$ propagate to the boundary. Modes with $|\lambda|>\omega$ carry more momentum along the horizon than their energy allows at the boundary, and a potential barrier confines them near the horizon. We call them deep, take the branch $\lambda>\omega>0$, that is $p_v<0<p_u$ (the other follows by exchanging chiralities), and measure their depth by
\begin{equation}
\Lambda=\lambda-\omega=2|p_v|\equiv 2b .
\label{e2.9}
\end{equation}
The right-moving frequency of a deep mode is negative, $p_v=-b$. The half-depth $b$ is the chiral momentum the mode lacks to reach the boundary, and this deficit sets every rate below.

At $N=\infty$ the operator $\mathcal O$ is a generalized free field \cite{r34,r66}, with one pair of oscillators $a(k),a^\dagger(k)$ serving every quadrant,
\begin{equation}
\mathcal O^{\Sigma}_k=\gamma_{\Sigma}(k)\,a^\dagger(k)+\gamma_{\Sigma}^*(-k)\,a(-k),\qquad [a(k),a^\dagger(k')]=(2\pi)^2\delta^2(k-k').
\label{e2.10}
\end{equation}
Then $[\mathcal O^{W\dagger}_k,\mathcal O^W_{k'}]=(2\pi)^2\delta^2(k-k')\rho_W(k)$, so $a^\dagger_{W,k}=\mathcal A_k\mathcal O^W_k$ with the amplification factor $\mathcal A_k=\rho_W(k)^{-1/2}$ creates one normalized quantum in the bulk Rindler mode. This is the HKLL dictionary in momentum space \cite{r2,r28}. For a wave packet $\hat f$ centred on a deep $k_0$, the wedge representative of the bulk mode is
\begin{equation}
X_A(f)=\int_{\omega>0}\!\frac{d^2k}{(2\pi)^2}\,\hat f(k)\,\mathcal A_k\,\mathcal O^{W}_k+\text{h.c.}
\label{e2.11}
\end{equation}
It is a single-trace operator smeared in $D(A)$ and is defined at every $N$. The amplification $\mathcal A_k$ grows as $e^{\pi\Lambda/2}$ and undoes the tunnelling suppression: the weaker the mode on $D(A)$, the more it must be amplified. Interactions are amplified with it, which gives \eqref{e1.1}.

\subsection{Unruh thermality and mirror operators}\label{s2.4}

An observer confined to the wedge sees the vacuum as a thermal state of the boost generator $\mathcal K$. Let $J_A$ be the antiunitary reflection that exchanges the two wedges. For any operator $Y$ on $A$ \cite{r48,r52},
\begin{equation}
J_A\,\mathcal O(x)\,J_A=\mathcal O(-x)^\dagger,\qquad J_A\,e^{-\pi\mathcal K}\,Y\,\vac=Y^\dagger\,\vac .
\label{e2.12}
\end{equation}
The second relation says that half a turn around the Euclidean thermal circle carries the right wedge to the left one. Both relations hold at every $N$. They make the vacuum a thermofield double of the two wedges: an excitation created by an operator on one side can equally be created from the other side. For a wedge operator $A_1$, the mirror operator, written with a tilde as in ref.~\cite{r54},
\begin{equation}
\tilde A_1=J_A\,e^{-\pi\mathcal K}A_1^\dagger\,e^{\pi\mathcal K}\,J_A,\qquad \tilde A_1\,\vac=A_1\vac ,
\label{e2.13}
\end{equation}
lives in the complementary wedge and creates the same state \cite{r48,r52}. It is defined when the profile of $A_1$ in Rindler time continues to imaginary time $i\pi$. The same operators describe black-hole interiors \cite{r54}. For a smeared field, $\widetilde{\mathcal O^W(g)}=\mathcal O^{W'}(\tilde g)$ with
\begin{equation}
|\hat{\tilde g}(k)|=e^{\pi\omega}\,|\hat g(k)| .
\label{e2.14}
\end{equation}
Creating a quantum of energy $\omega$ from the far side costs the Boltzmann factor $e^{\pi\omega}$, so the high-frequency tail of $g$ must decay fast enough.

\subsection{Scalar and one-graviton probe states}\label{s2.5}

We compare the representatives on states $|\psi\rangle=A_1\vac$ created by two kinds of wedge operator $A_1$.

\emph{Scalar excitations.} $A_1=\prod_{i=1}^n\mathcal O^W(g_i)$, where each $g_i$ is a smooth function localized in $W$ and averaged over Rindler time. The spread in Rindler time limits the energy of the excitation and hence the cost of its mirror. For a Gaussian spread of width $\tau$ the Boltzmann factor in \eqref{e2.14} is at most
\begin{equation}
\sup_\omega e^{\pi\omega-\tau^2\omega^2/2}=e^{\pi^2/2\tau^2}.
\label{e2.15}
\end{equation}
For band-limited profiles it is $e^{\pi E}$, with $E$ the sum of the highest boost frequencies contained in the $g_i$. The limit $\tau\to0$ removes the averaging.

\emph{Stress-tensor excitations.} The right-moving stress tensor creates boundary gravitons. In the coordinate $v$ on the half-lines $x^-=\mp e^{-v}$ we define its modes of boost frequency $s$,
\begin{equation}
Q^\mp_s=\frac{1}{2\pi\sqrt c}\int dv\,e^{-isv}\,|x^-|^2\,T(x^-),\qquad x^-=\mp e^{-v}.
\label{eq:stress-modes}
\end{equation}
$Q^-_s$ is supported on the wedge side $x^-<0$ and equals $c^{-1/2}L_\xi$ with $\xi=e^{-isv}\partial_v$. $Q^+_s$ is its counterpart on $x^->0$, and $Q_s$ without a superscript means $Q^-_s$. The factor $c^{-1/2}$ normalizes the graviton two-point function to order one. For vector fields $\xi_1,\xi_2$ the Virasoro algebra reads $[L_{\xi_1},L_{\xi_2}]=-iL_{\xi_1'\xi_2-\xi_1\xi_2'}+\frac{ic}{24\pi}\int\xi_2\,\xi_1'''$ in the coordinate $x^-$, and in the coordinate $v$ the central density $\xi_1'''$ becomes $\xi_1'''-\xi_1'$. In boost modes,
\begin{equation}
[Q^-_{-r},Q^-_s]=2\pi\delta(s-r)\,\Pi(s)+\frac{s+r}{\sqrt c}\,Q^-_{s-r},\qquad \Pi(s)=\frac{s(1+s^2)}{24\pi}.
\label{e2.16}
\end{equation}
The first term, with graviton spectral density $\Pi(s)$, makes the $Q^-_s$ free oscillators at $c=\infty$. The second is the three-graviton vertex, suppressed by $c^{-1/2}$. The one-graviton state $Q^-_s\vac$ has the thermal weight $w_-(s)=\Pi(s)/(1-e^{-2\pi s})$, independent of $c$. The thermofield relation \eqref{e2.12} connects the modes on the two sides,
\begin{equation}
Q^-_\ell\,\vac=e^{\pi\ell}\,Q^+_\ell\,\vac .
\label{e2.17}
\end{equation}

We consider one-graviton states $Q^-(g)\vac=\int\frac{ds}{2\pi}g(s)Q^-_s\vac$ whose frequencies lie in a finite band $I$ that excludes zero and has upper edge $E$. The bulk cubic coupling dual to $C_{\mathcal{OOO}}$ is $O(1/N)$ and the gravitational coupling is $O(c^{-1/2})$. We add the gravitational dressing \cite{r56} in \cref{s5} and return to the multi-trace expansion of the interacting field \cite{r13,r14} in \cref{s6.2}.

\section{From evanescent wedge modes to propagating cone modes}\label{s3}

We invert the quadrant relations \cite{r32,r33} to obtain the cone representative used in \cref{s4,s5}.

\textbf{The amplification is a ratio of spectral densities.} Inserting \eqref{e2.7} and \eqref{e2.6} in \eqref{e2.8},
\begin{equation}
\rho_W(k)=\frac{\sinh\pi\omega}{4\pi^2}\,\big|\Gamma(h+ip_u)\,\Gamma(h+ip_v)\big|^2,\qquad
\rho_F(k)=\frac{\sinh\pi\lambda}{4\pi^2}\,\big|\Gamma(h+ip_u)\,\Gamma(h+ip_v)\big|^2 .
\label{e3.1}
\end{equation}
The two densities differ by exchanging the boost frequency $\omega$ with the dilatation frequency $\lambda$, that is, by $p_v\to-p_v$: the future cone is thermal with respect to dilatations, as the wedge is with respect to boosts. Hence
\begin{equation}
\frac{\rho_F(k)}{\rho_W(k)}=\frac{\sinh\pi\lambda}{\sinh\pi\omega}=e^{\pi\Lambda}\,\frac{1-e^{-2\pi\lambda}}{1-e^{-2\pi\omega}}.
\label{e3.2}
\end{equation}
At fixed $\omega>0$ and $b\to\infty$, Stirling's formula gives $\rho_F\simeq\frac12|p_up_v|^{\Delta-1}$ and $\rho_W\simeq\frac12|p_up_v|^{\Delta-1}(1-e^{-2\pi\omega})e^{-\pi\Lambda}$. The wedge sees a deep mode with exponentially small weight, and the factor in \eqref{e1.1} is $\sqrt{\rho_F/\rho_W}$ up to $O(e^{-2\pi\omega})$. The cone sees the same mode with a weight that is algebraic in the momenta. On the vacuum, $\mathcal O^W_k\vac=(z_\omega/z_\lambda)\,\mathcal O^F_k\vac$ with $|z_\omega/z_\lambda|=e^{\pi p_v}=e^{-\pi b}$: a wedge mode is a cone mode rotated by half a period of the chiral thermal circle, $x^-\to e^{i\pi}x^-$, the continuation in eq.~(6.8) of ref.~\cite{r31}. The tunnelling factor is the Boltzmann factor of this rotation.

\textbf{A representative on the two cones.} At $N=\infty$ the modes of all quadrants combine the same two oscillators $a^\dagger(k)$ and $a(-k)$, so two cones suffice to rebuild the wedge operator. Matching the coefficients of $a^\dagger(k)$ and $a(-k)$ gives the two matching conditions $\alpha_kz_\lambda+\beta_kz_\lambda^{-1}=\mathcal A_kz_\omega$ and $\alpha_kz_\lambda^{-1}+\beta_kz_\lambda=\mathcal A_kz_\omega^{-1}$, with solution
\begin{equation}
a^\dagger_{W,k}=\alpha_k\,\mathcal O^F_k+\beta_k\,\mathcal O^P_k,\qquad
\frac{\alpha_k}{\mathcal A_k}=\frac{z_\omega z_\lambda-(z_\omega z_\lambda)^{-1}}{z_\lambda^2-z_\lambda^{-2}},\qquad
\frac{\beta_k}{\mathcal A_k}=\frac{z_\lambda/z_\omega-z_\omega/z_\lambda}{z_\lambda^2-z_\lambda^{-2}} .
\label{e3.3}
\end{equation}
The Gamma functions have cancelled, and
\begin{equation}
|\alpha_k|^2\rho_F=\frac{\sinh\pi\lambda}{\sinh\pi\omega}\,\frac{\cosh\pi(\lambda+\omega)-\cos\pi\Delta}{\cosh2\pi\lambda-\cos2\pi\Delta},\qquad
\Big|\frac{\beta_k}{\alpha_k}\Big|^2=\frac{\cosh\pi(\lambda-\omega)-\cos\pi\Delta}{\cosh\pi(\lambda+\omega)-\cos\pi\Delta} .
\label{e3.4}
\end{equation}
At large depth $|\alpha_k|^2\rho_F\to(1-e^{-2\pi\omega})^{-1}$ and $|\beta_k/\alpha_k|\to e^{-\pi\omega}$, the thermal ratio of Bogoliubov coefficients at the Unruh temperature \cite{r45}. The coefficients are power-law, $|\alpha_k|\simeq\sqrt{2/(1-e^{-2\pi\omega})}\,\allowbreak |p_up_v|^{-(\Delta-1)/2}$, and at $\omega\gg1$ the future-cone term dominates. At fixed small $\omega$ both cones contribute.

\textbf{Wave packets.} Let $\hat f_0(k)=\frac12e^{-\pi p_u^{(0)}}e^{-|k-k_0|^2/2\sigma^2}$ be a Gaussian envelope of width $\sigma$ centred on the deep momentum $k_0=(p_u^{(0)},p_v^{(0)})$. The profiles
\begin{equation}
\hat f_W=\hat f_0\,\big(z_\lambda^2-z_\lambda^{-2}\big),\quad \hat f_F=\hat f_0\,\Big(z_\omega z_\lambda-\frac{1}{z_\omega z_\lambda}\Big),\quad \hat f_P=\hat f_0\,\Big(\frac{z_\lambda}{z_\omega}-\frac{z_\omega}{z_\lambda}\Big)
\label{e3.5}
\end{equation}
satisfy both matching conditions without the denominators of \eqref{e3.3}. With $\int_k\equiv\int d^2k/(2\pi)^2$ we define the wedge and cone representatives
\begin{equation}
X_A=\int_k \hat f_W\,\mathcal O^W_k+\text{h.c.},\qquad X_C=\int_k\big(\hat f_F\,\mathcal O^F_k+\hat f_P\,\mathcal O^P_k\big)+\text{h.c.}
\label{e3.6}
\end{equation}
Here $X_A$ is \eqref{e2.11} with $\hat f(k)=[\hat f_W(k)+\hat f_W^*(-k)]\sqrt{\rho_W(k)}$ for $\omega>0$. The subscript $C$ marks the representative on the two cones. At $N=\infty$ the two agree, $X_C=X_A$. Let $\Lambda_0=\Lambda(k_0)$ be the packet depth. In position space $X_C$ has a smearing function $g_C$ whose norm is polynomial in $\Lambda_0$, while the smearing function $g_A$ of $X_A$ carries the additional factor $e^{\pi\Lambda_0/2}$.

At finite $N$ both remain single-trace operators smeared with fixed functions, and interactions separate them. By \eqref{e2.3} the correlators of $X_C$ have an ordinary $1/N$ expansion with coefficients polynomial in the depth. We therefore use $X_C$ as the reference and measure how far $X_A$ departs from it.

\section{\texorpdfstring{Wedge and cone reconstruction at finite $N$}{Wedge and cone reconstruction at finite N}}\label{s4}

We turn the difference between the wedge and cone representatives into a commutator with a mirror operator. The commutator gives the optimal error on a pair of states related by a complementary unitary, and an upper bound for scalar probes under large-$N$ counting.

\subsection{Reconstruction error as a commutator with the mirror operator}\label{s4.1}

\begin{figure}[htbp]
\centering
\includegraphics{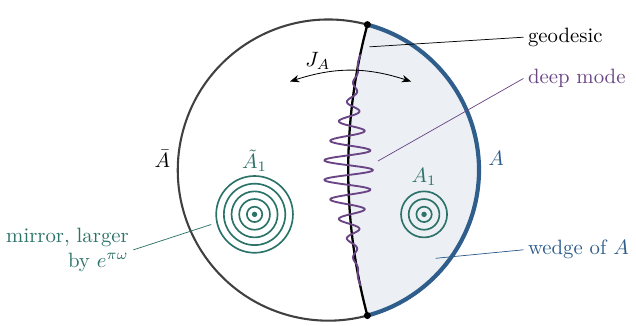}
\caption{A time slice of the bulk. The excitation $A_1$ and its mirror $\tilde A_1$ create the same state. The cone representative $X_C$ of the deep mode reaches both sides of the geodesic, and its commutator with $\tilde A_1$ is the reconstruction error \eqref{e4.2}.}\label{fig:mirror}
\end{figure}

At finite $N$ the two operators still create the same state from the vacuum, $X_A\vac=X_C\vac$, because only the two-point amplitudes \eqref{e2.7} and the two matching conditions enter. The wedge representative also commutes with everything in the complementary wedge. For any product $Y'$ of fields smeared in $W'$,
\begin{equation}
X_A\,Y'\,\vac=Y'\,X_A\,\vac=Y'\,X_C\,\vac .
\label{e4.1}
\end{equation}
By the Reeh--Schlieder property \cite{r28,r52} the states $Y'\vac$ approximate every state, so \eqref{e4.1} fixes the action of $X_A$. We now take an excitation $A_1\vac$ made in the wedge and recreate it from the other side by the mirror, $Y'=\tilde A_1$ (\cref{fig:mirror}). It follows that
\begin{equation}
(X_A-X_C)\,A_1\,\vac=(X_A-X_C)\,\tilde A_1\vac=\big[\tilde A_1,\,X_C\big]\,\vac .
\label{e4.2}
\end{equation}
At $N=\infty$ the cone representative commutes with the complementary wedge. At finite $N$ the commutator measures how strongly interactions couple the cone operator to the far side. The large amplification of $X_A$ has dropped out, and the only exponential left is the Boltzmann factor \eqref{e2.14} of the mirror.

\subsection{Minimum two-state error for a unitary in the opposite wedge}\label{s4.2}

An operator on $A$ commutes with a unitary $U$ acting in the complementary wedge. This fixes how well any such operator can imitate a target operator $X$ on both $\vac$ and $U\vac$. The two errors of a bounded operator $Y$ on $A$ are the distances of the single state $Y\vac$ from $X\vac$ and from $U^\dagger XU\vac$. The larger one is at least half the distance between these two states, and the midpoint is approached because operators on $A$ acting on the vacuum approximate every state. Therefore
\begin{equation}
\inf_{Y}\max\big\{\|(Y-X)\vac\|,\ \|(Y-X)U\vac\|\big\}=\tfrac12\,\big\|[X,U]\,\vac\big\| .
\label{e4.3}
\end{equation}
For $X=X_C$, the wedge representative $X_A$ has errors $0$ and $\|[U,X_C]\vac\|$. It is within a factor of two of the optimum.

\subsection{\texorpdfstring{Large-$N$ bounds for smeared scalar probes}{Large-N bounds for smeared scalar probes}}\label{s4.3}

For scalar excitations the squared norm of \eqref{e4.2} is a sum of $(2n+2)$-point functions smeared with $g_C$ and the mirrored profiles $\tilde g_i$. The free-field pairings cancel, because $X_C=X_A$ commutes with $\tilde A_1$ at $N=\infty$. Every surviving term contains at least one connected four-point function or two connected three-point functions and is $O(N^{-2})$ by \eqref{e2.3}. Let $C$ denote constants independent of $N$ and depth, and $\mathrm{poly}(\cdot)$ polynomials with such coefficients. For band-limited profiles \eqref{e2.14} gives
\begin{equation}
\big\|(X_A-X_C)A_1\vac\big\|\;\le\;\frac{C_n}{N}\,\|g_C\|\prod_{i}\|\tilde g_i\|\;\le\;\frac{C_n}{N}\,\mathrm{poly}(\Lambda_0)\,e^{\pi E}\prod_i\|g_i\| .
\label{e4.4}
\end{equation}
Applying \eqref{e2.3} directly to $X_A-X_C$, with the amplified $g_A$ and no mirror, gives a second bound with $e^{\pi\Lambda_0/2}$ in place of $e^{\pi E}$. Together,
\begin{equation}
\big\|(X_A-X_C)A_1\vac\big\|\;\le\;\frac{\mathrm{poly}(\Lambda_0)}{N}\,\min\!\big\{e^{\pi\Lambda_0/2},\,e^{\pi E}\big\} .
\label{e4.5}
\end{equation}
The first exponential comes from amplifying the mode, the second from the mirror of the probe. The smaller one bounds the error. For insertions averaged over Rindler time with Gaussian widths $\tau_i$,
\begin{equation}
\big\|(X_A-X_C)|\psi\rangle\big\|\;\le\;\frac{\mathrm{poly}(\Lambda_0)}{N}\,\min\!\Big\{e^{\pi\Lambda_0/2},\,\exp\Big[\sum_i\frac{\pi^2}{2\tau_i^2}\Big]\Big\} .
\label{e4.6}
\end{equation}
For fixed widths the error grows polynomially in depth, so a soft scalar probe also sees no logarithmic wall. For a single insertion the mirror factor reaches $N$ at
\begin{equation}
\tau_*=\frac{\pi}{\sqrt{2\ln N}} ,\qquad\text{equivalently}\qquad E_*=\frac1\pi\ln N .
\label{e4.7}
\end{equation}
As $\tau\to0$ the minimum selects $e^{\pi\Lambda_0/2}$. The coefficients of the bound depend on the smearing widths, and \cref{s6.2} treats separated point insertions directly.

The power of $N$ is attained. The overlap of $(X_A-X_C)\mathcal O^W(g_1)\vac$ with another one-particle state $\mathcal O(g_2)\vac$ is a smeared three-point function, equal to $C_{\mathcal{OOO}}$ times an $N$-independent number. In momentum space the Lorentzian three-point function is a product of two chiral functions (eq.~(53) of ref.~\cite{r58}), so this number is nonzero for generic $g_2$.

\section{\texorpdfstring{Stress-tensor dressing and the $\ln N$ wall}{Stress-tensor dressing and the ln N wall}}\label{s5}

We first compute the response of the bare representatives to one graviton. A dressing with one stress tensor cancels it, and a second insertion cancels the residual that remains. At each order we derive the outgoing state, an upper bound uniform on the band, and a lower bound from an explicit packet. Together they give the rates \eqref{eq:summary}.

\subsection{Chiral momentum transfer from a boundary graviton}\label{s5.1}

\textbf{The mismatch operator.} The error for a single mode is carried by
\begin{equation}
D_k=\mathcal A_k\,\mathcal O^W_k-\alpha_k\,\mathcal O^F_k-\beta_k\,\mathcal O^P_k ,
\label{e5.1}
\end{equation}
the difference of the wedge and cone representatives of $a^\dagger_{W,k}$. The matching conditions give $D_k\vac=0$ at every $c$, since this uses only the two-point function.

\textbf{Ward identity.} In the coordinate $v$ on $x^-<0$ the rescaled field is a primary of weight $h$, and \eqref{e2.2} with $\xi=e^{-isv}\partial_v$ gives its commutator with $Q_s$ in the two quadrants with $x^-<0$, $\Sigma=W,P$. In frequency space
\begin{equation}
[Q_s,\mathcal O^{\Sigma}_k]=\frac{p_v+(1-h)s}{\sqrt c}\,\mathcal O^{\Sigma}_{k_s},\qquad k_s=(p_u,\,p_v+s),\qquad \Sigma=W,P .
\label{e5.2}
\end{equation}
The scalar absorbs the graviton: its right-moving frequency rises by $s$, with a vertex linear in the momenta. The same graviton commutes with $\mathcal O^F$, because a right-moving current at $x^-<0$ commutes with local operators at $x^->0$. Only part of $D_k$ therefore responds, and the cancellation that made $D_k\vac=0$ is lost.

Since $D_k\vac=0$, $D_kQ_s\vac=-[Q_s,D_k]\vac$. By \eqref{e5.2} this is proportional to $[\mathcal A_k\gamma_{W}(k_s)-\allowbreak\beta_k\gamma_{P}(k_s)]\,|k_s\rangle$. Under $p_v\to p_v+s$ both $z_\omega$ and $z_\lambda^{-1}$ in \eqref{e2.7} acquire the factor $e^{\pi s/2}$. By the first matching condition the bracket equals $e^{\pi s/2}\,[G(k_s)/G(k)]\,\alpha_k\gamma_{F}(k)$. Therefore, up to a phase, $D_kQ_s\vac=\mathcal E_h\,|k_s\rangle$ with
\begin{equation}
\mathcal E_h(b,s)=\frac{|\alpha_k\gamma_{F}(k)|}{\sqrt c}\;\big|b+(h-1)s\big|\;e^{\pi s/2}\,\frac{|\Gamma(h+i(s-b))|}{|\Gamma(h+ib)|},
\label{e5.3}
\end{equation}
where $|\alpha_k\gamma_{F}|^2=|\alpha_k|^2\rho_F/(1-e^{-2\pi\lambda})$, which by \eqref{e3.4} is of order one and tends to $(1-e^{-2\pi\omega})^{-1}$. Equation \eqref{e5.3} holds at finite $c$, for every Virasoro primary, and is independent of $C_{\mathcal{OOO}}$ and of the counting \eqref{e2.3}.

\begin{figure}[htbp]
\centering
\includegraphics[width=\linewidth]{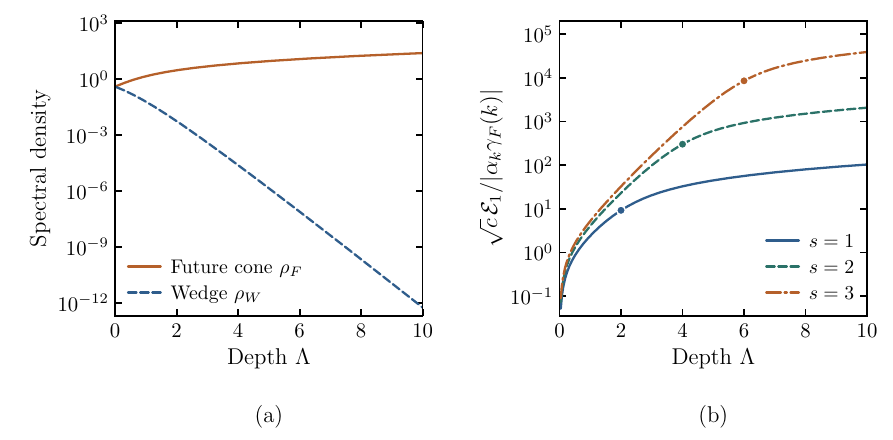}
\caption{Boundary response at $\Delta=2$ and $\omega=5$. (a) Wedge and future-cone densities. (b) Bare mismatch \eqref{e6.2} without the factors $c^{-1/2}$ and $|\alpha_k\gamma_F|$. Points mark $\Lambda=2s$, where a graviton of frequency $s$ supplies the entire deficit.}\label{figure1}
\end{figure}

\textbf{Crossover.} By Stirling's formula the exponential factor in \eqref{e5.3} is
\begin{equation}
\exp\Big[\frac{\pi}{2}\big(s+b-|s-b|\big)\Big]=e^{\pi\min(s,\,b)},\qquad s,b\ge0 .
\label{e5.4}
\end{equation}
Each unit of chiral momentum supplied by the graviton lowers the tunnelling exponent by $\pi$. For $s>b$ nothing is left to supply, and the exponential saturates at $e^{\pi b}=e^{\pi\Lambda/2}$. \Cref{figure1} shows the crossover for $\Delta=2$.

\begin{figure}[htbp]
\centering
\includegraphics{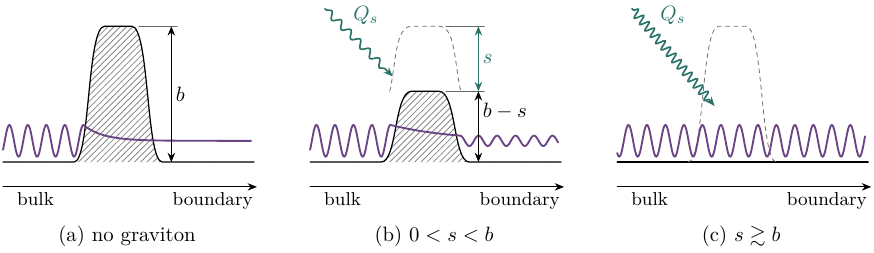}
\caption{A graviton lowers the barrier between the deep mode and the boundary. (a) The missing chiral momentum $b=\Lambda/2$ sets its height. (b) A graviton of frequency $s<b$ leaves $b-s$. (c) For $s\gtrsim b$ the mode reaches the boundary unsuppressed.}\label{fig:kick}
\end{figure}

\Cref{fig:kick} gives the picture. On a band with fixed upper edge $E$ the mismatch is a power of $b$ times $e^{\pi E}/\sqrt c$. It stays small until $b$ reaches a power of $c$, and no depth of order $\ln c$ is singled out. A graviton with $s\gtrsim b$ supplies the entire deficit and exposes the full tunnelling exponential $e^{\pi b}$. The logarithmic wall is a property of probes whose energy follows the deficit. Related probes appear in refs.~\cite{r9,r12}. The stress response \eqref{e5.4} shows the same competition as the scalar bound \eqref{e4.5}, here derived from the Ward identity alone.

Left-moving gravitons give an exponentially small mismatch, because the mode lacks no left-moving momentum. This mismatch is $\beta_ke^{\pi s}\mathcal O^P$ at shifted $p_u$ acting on the vacuum, with norm $O(e^{-2\pi b})$ up to powers of $b$. We therefore restrict to right-moving gravitons.

\subsection{First-order dressing and cancellation of the bare response}\label{s5.2}

The bare scalar responds to a graviton because it carries no gravitational field of its own. We surround it with a cloud of one stress tensor whose response to $Q_s$ is opposite to that of the scalar. Collect the terms of $D_k$ that live at $x^-<0$ into
\begin{equation}
V_t=\mathcal A_k\,\mathcal O^W_{k_t}-\beta_k\,\mathcal O^P_{k_t},\qquad D_k=V_0-\alpha_k\,\mathcal O^F_k ,
\label{e5.5}
\end{equation}
with $\mathcal A_k,\alpha_k,\beta_k$ held at the original $k$. Three relations are needed. First, the matching conditions at shifted frequency give $V_t\vac=\alpha_ke^{\pi t}\mathcal O^F_{k_t}\vac$, by the computation that led to \eqref{e5.3}. Since $Q^+$ commutes with the fields in $V_t$, which have $x^-<0$, \eqref{e2.17} then gives
\begin{equation}
V_t\,Q^-_\ell\,\vac=\alpha_k\,e^{\pi(t+\ell)}\,Q^+_\ell\,\mathcal O^F_{k_t}\,\vac .
\label{e5.6}
\end{equation}
Second, the Ward identity \eqref{e5.2} reads $[Q^-_s,V_t]=c^{-1/2}\,[p_v+t+(1-h)s]\,V_{t+s}$, so the signed form of \eqref{e5.3} is $D_kQ^-_s\vac=-c^{-1/2}[p_v+(1-h)s]\,V_s\vac$. Third, two charges on the same half-line contract through the central term of \eqref{e2.16}.

\textbf{The dressed operators.} Let $\chi$ be a smooth frequency cutoff, even unless stated otherwise, equal to one on the band $I$ and zero near $r=0$ and at large $|r|$, and
\begin{equation}
H_k(r)=\frac{p_v+(1-h)\,r}{\Pi(r)}\,\chi(r),\qquad H_k(r)\big|_{\Delta=2}=-\frac{24\pi\,b}{r(1+r^2)}\,\chi(r).
\label{e5.7}
\end{equation}
This dressing kernel is the scalar--graviton vertex of \eqref{e5.2} divided by the graviton spectral density of \eqref{e2.16}, as in first-order perturbation theory. The dressed mismatch operator is
\begin{equation}
D^{(1)}_k=D_k+\frac{1}{\sqrt c}\int\!\frac{dr}{2\pi}\,H_k(r)\Big[V_r\,Q^-_{-r}-\alpha_k\,Q^+_{-r}\,\mathcal O^F_{k_r}\Big].
\label{e5.8}
\end{equation}

Each representative keeps its region. The wedge representative acquires $\mathcal A_k\mathcal O^W_{k_r}Q^-_{-r}$, a product of a stress tensor and a scalar, both in $D(A)$. The cone representative acquires $\beta_k\mathcal O^P_{k_r}Q^-_{-r}$ in $P$ and $\alpha_kQ^+_{-r}\mathcal O^F_{k_r}$ in $F$, in this operator order.

\textbf{The dressed representatives agree on the vacuum.} By \eqref{e5.6} with $\ell=-t$, the two terms in the bracket of \eqref{e5.8} agree on $\vac$ for each $r$, so $D^{(1)}_k\vac=0$. Both representatives acquire the same correction to the state they create. At $\Delta=2$ its norm relative to the bare mode approaches $2.04\,b/\sqrt c$ for a cutoff at $|r|=1$. This is small when $b=O(\ln c)$, so the dressed operators still create the bulk mode.

Each term of the dressing carries the same $\mathcal K_u$ and $\mathcal K_v$ charges as the bare mode. The boost and dilatation charges, which the gravitational constraints fix at infinity, are thus unchanged. The dressing screens the response at finite frequency: the dressed wedge operator commutes with $Q^-_s$ for $s\in I$ up to $O(1/c)$.

\textbf{Cancellation.} Act with \eqref{e5.8} on $Q^-_s\vac$ and move $Q^-_s$ to the left. It commutes with the future-cone term. In the other term the central part of $[Q^-_{-r},Q^-_s]$ contributes $c^{-1/2}H_k(s)\Pi(s)\,V_s\vac=c^{-1/2}[p_v+(1-h)s]\,V_s\vac$ for $s\in I$, which cancels $D_kQ^-_s\vac$ exactly. The terms in which $Q^-_s$ has passed through everything vanish because $D^{(1)}_k\vac=0$. What remains are the three-graviton vertex of \eqref{e2.16} and the scalar--graviton vertex acting on $V_r$:
\begin{equation}
D^{(1)}_k\,Q^-_s\,\vac=\frac1c\int\!\frac{dr}{2\pi}\,H_k(r)\Big[(s+r)\,V_r\,Q^-_{s-r}-\big(p_v+r+(1-h)s\big)\,V_{r+s}\,Q^-_{-r}\Big]\vac .
\label{e5.9}
\end{equation}
Applying \eqref{e5.6} gives
\begin{equation}
D^{(1)}_k\,Q^-_s\,\vac=\frac{\alpha_k\,e^{\pi s}}{c}\int\!\frac{dr}{2\pi}\,H_k(r)\Big[(s+r)\,Q^+_{s-r}\,\mathcal O^F_{k_r}-\big(p_v+r+(1-h)s\big)\,Q^+_{-r}\,\mathcal O^F_{k_{r+s}}\Big]\vac .
\label{e5.10}
\end{equation}
The cloud absorbs the incoming graviton and re-emits another one: the remainder is a scalar in the future cone accompanied by one graviton.

\subsection{\texorpdfstring{The residual scalar--graviton amplitude at finite $c$}{The residual scalar-graviton amplitude at finite c}}\label{s5.3}

Substituting $t=r+s$ in the second term of \eqref{e5.10},
\begin{equation}
\begin{aligned}
&D^{(1)}_k\,Q^-_s\,\vac=\frac{\alpha_k\,e^{\pi s}}{c}\int\!\frac{dt}{2\pi}\,K_s(t)\,Q^+_{s-t}\,\mathcal O^F_{k_t}\,\vac,\\
&K_s(t)=H_k(t)\,(s+t)-H_k(t-s)\,(p_v+t-hs),
\end{aligned}
\label{e5.11}
\end{equation}
with $K_s$ smooth and of compact support. The state $Q^+_\ell\mathcal O^F_{k_t}\vac$ contains a graviton of frequency $\ell$ and a scalar of momentum $k_t$. When the two are treated as independent, which we call the factorized approximation, its norm is the product of the graviton weight $w_+(\ell)=\Pi(\ell)/(e^{2\pi\ell}-1)$, from \eqref{e2.16}--\eqref{e2.17}, and the scalar weight $|\gamma_{F}(k_t)|^2=|\gamma_{F}(k)|^2\mu(b-t)/\mu(b)$. States with different $t$ are then orthogonal, and states with different $s$ are orthogonal exactly by conservation of $\mathcal K_v$. Without the momentum delta functions, the squared norm density at fixed $k$ and $s$ is
\begin{equation}
\mathcal R_s^2=\frac{|\alpha_k\gamma_{F}(k)|^2\,e^{2\pi s}}{c^2}\int\!\frac{dt}{2\pi}\,|K_s(t)|^2\,w_+(s-t)\,\frac{\mu(b-t)}{\mu(b)}.
\label{e5.12}
\end{equation}

\textbf{The interaction correction is exact.} For a scalar packet $f(k)$ and a graviton packet $g(s)$ on the band $I$, with $D^{(1)}(f)=\int\frac{d^2k}{(2\pi)^2}f(k)D^{(1)}_k$, the squared norm of $c\,D^{(1)}(f)Q^-(g)\vac$ is a smeared correlator $\langle\mathcal O\,TT\,\mathcal O\rangle$. The graviton propagator $\langle TT\rangle$ gives the factorized squared norm $\mathcal R_{\rm fact}^2$, whose density is $c^2\mathcal R_s^2$ in \eqref{e5.12}. The remaining terms, in which the gravitons couple to the scalar, are suppressed by $1/c$ with a coefficient that depends on $h$ alone. We can therefore read it off from any theory with the same $h$. We choose a free boson $\varphi$ with $c=1$, with $\mathcal O=\partial\varphi\bar\partial\varphi$ for $h=1$ and $\mathcal O=\sqrt2\cos(q_0\varphi)$ for other $h$, where the momentum $q_0$ gives weights $(h,h)$. With $\mathcal R_1$ the full norm in that theory,
\begin{equation}
\begin{gathered}
c^2\,\big\|D^{(1)}(f)\,Q^-(g)\,\vac\big\|^2=\big(1-c^{-1}\big)\,\mathcal R_{\rm fact}^2+c^{-1}\,\mathcal R_1^2\\
\Longrightarrow\quad \big\|D^{(1)}(f)\,Q^-(g)\,\vac\big\|\ge\frac{\sqrt{1-1/c}}{c}\,\mathcal R_{\rm fact}.
\end{gathered}
\label{e5.13}
\end{equation}
For $c\ge1$, \eqref{e5.13} holds for every $\Delta>0$, independently of $C_{\mathcal{OOO}}$. For $c>1$ gravitational interactions therefore cannot cancel the factorized amplitude.

\textbf{Exponential dependence for general $\Delta$.} Let $x_+=\max(x,0)$. The Boltzmann tails of $w_+$ and $\mu$, with the prefactor of \eqref{e5.12}, give the exponential $\exp\{2\pi[s-(s-t)_+-(t-b)_+]\}$, whose largest value over $t$ is $e^{2\pi\min(s,b)}$. The kernel $K_s$ is at most of order $b^2$. Thus for fixed $\omega>0$, $h>0$ and a fixed band,
\begin{equation}
\frac{\mathcal R_s}{\sqrt{w_-(s)}}\;\le\;\frac{\mathrm{poly}(b)}{c}\,\min\big\{e^{\pi b},\,e^{\pi E}\big\},\qquad s\in I .
\label{e5.14}
\end{equation}
A band whose upper edge grows with $\ln N$ at fixed lower edge obeys the same estimate, since the kernel stays polynomial in its width. For $c\sim N^2$ the factorized error therefore vanishes as $N\to\infty$ when
\begin{equation}
\Lambda\le\left(\frac4\pi-\epsilon\right)\ln N,\qquad 0<\epsilon<4/\pi\quad\text{fixed}.
\label{e5.15}
\end{equation}
There the bound is $N^{-\pi\epsilon/2}$ up to powers of $\ln N$. The next subsection shows for $h=1$ and finite $c$ that the error does reach order one at $\Lambda=(4/\pi)\ln N+O(1)$.

\subsection{One soft graviton and the threshold after the first dressing}\label{s5.4}

We now follow the deficit: the graviton band reaches the missing chiral momentum of the mode. At $\Delta=2$ upper and lower bounds then meet. Let $B=\Lambda_0/2$ be the half-depth of the packet, whose modes have $b=B+O(1)$. Take a unit wave packet for the bulk mode,
\begin{equation}
f_B(p_u,p_v)=f(x,y),\qquad x=p_u-B-\omega_0,\quad y=p_v+B,
\label{eq:packet}
\end{equation}
where $x,y$ are now momentum offsets from the centre of the packet. The profile $f\ge0$ is smooth, vanishes for $|x|$ or $|y|$ above $d_f$, and has unit norm with measure $dx\,dy/(2\pi)^2$. The central boost frequency $\omega_0>2d_f$ keeps $\omega>0$. We write $D^{(0)}=D$. For fixed $s_0,d>0$ choose a smooth even cutoff $\chi_B$ between zero and one, equal to one for $s_0\le|t|\le B+d$ and zero for $|t|\le s_0/2$ or $|t|\ge B+d+1$. Let $\mathcal C_B$ contain the vacuum and all one-graviton states with frequencies in $[s_0,B+d]$. As $B\to\infty$, uniformly in $c\ge2$,
\begin{equation}
\big\|D^{(0)}(f_B)\big|_{\mathcal C_B}\big\|\asymp\frac{e^{\pi B}}{\sqrt c\,B},\qquad
\big\|D^{(1)}(f_B)\big|_{\mathcal C_B}\big\|\asymp\frac{e^{\pi B}}{c}.
\label{e5.16}
\end{equation}
For $c\sim N^2$ the linear representatives differ at order one at $\Lambda=\frac2\pi\ln N+O(\ln\ln N)$ and the dressed ones at $\Lambda=\frac4\pi\ln N+O(1)$.

\textbf{The outgoing amplitude.} The outgoing scalar has left-moving offset $x$ and right-moving frequency $p_v'=p_v+t$, and the outgoing graviton has frequency $\ell=s-t$. Different components $y$ of the packet, with $t=B+p_v'-y$ and $s=t+\ell$, feed the same final state, and their amplitudes add. At $\Delta=2$ the scalar weight is $|\alpha_k\gamma_{F}(k_t)|^2e^{2\pi t}=\gamma_B^2\,e^{2\pi b}\,\kappa(p_v')/\kappa(b)$, with
\begin{equation}
\kappa(q)=\frac{q}{1-e^{-2\pi q}},\qquad w_-(q)=\frac{(1+q^2)\,\kappa(q)}{24\pi},\qquad \gamma_B=|\alpha_k\gamma_{F}(k)| .
\label{eq:thermal-weights}
\end{equation}
Here $\kappa$ is the thermal weight of a chiral current, with $\kappa(0)=1/(2\pi)$. By \eqref{e6.2}, $\gamma_B$ is of order one and tends to $\gamma_\infty=[1-e^{-2\pi\omega}]^{-1/2}$. From \eqref{e5.11} and \eqref{e5.6} the factorized amplitude is, up to a phase common to all $y$,
\begin{equation}
\begin{aligned}
\Phi(x,p_v',\ell)&=e^{\pi B}\sqrt{w_-(\ell)\,\kappa(p_v')}\int\!\frac{dy}{2\pi}\;f(x,y)\,g(s)\,K_s(t)\,\frac{\gamma_B\,e^{-\pi y}}{\sqrt{\kappa(b)}},\\
\mathcal R_{\rm fact}^2&=\int\!\frac{dx\,dp_v'\,d\ell}{(2\pi)^3}\,|\Phi|^2 .
\end{aligned}
\label{e5.17}
\end{equation}
The phase is common because at $\Delta=2$ the coefficient $\alpha_k$ of \eqref{e3.3} is real with a fixed sign, and the phase of $\gamma_{F}(k_t)$ depends on $(p_u,p_v')$ only.

\textbf{A soft outgoing graviton.} Send in a graviton at the deficit, $g_B(s)=f_1(s-B)/\sqrt{w_-(s)}$, where $f_1\ge0$ is a fixed smooth profile that vanishes beyond distance $d$ and has $\int\frac{ds}{2\pi}f_1^2=1$. Look for a soft graviton coming out, with $\ell$ in a fixed interval above $s_0$ and $p_v'+\ell$ of order one. There $\chi_B(t-s)=1$, and the second term of $K_s$ dominates:
\begin{equation}
K_s(t)=-\big(p_v-\ell\big)\,\frac{p_v}{\Pi(-\ell)}+(s+t)H_k(t)=\frac{b\,(b+\ell)}{\Pi(\ell)}+O\Big(\frac1B\Big)=\frac{B^2}{\Pi(\ell)}\Big[1+O\Big(\frac1B\Big)\Big].
\label{e5.18}
\end{equation}
The hard graviton gives its momentum to the scalar, and the cloud releases a soft graviton with the large vertex $b(b+\ell)$. The normalizations supply $[\kappa(b)\,w_-(s)]^{-1/2}\simeq\sqrt{24\pi}/B^2$. Hence
\begin{equation}
e^{-\pi B}\,\Phi(x,p_v',\ell)\;\longrightarrow\;\sqrt{24\pi}\;\frac{\sqrt{w_-(\ell)\,\kappa(p_v')}}{\Pi(\ell)}\int\!\frac{dy}{2\pi}\,f(x,y)\,f_1(p_v'+\ell-y)\,\gamma_\infty\,e^{-\pi y}\qquad(B\to\infty).
\label{eq:soft-limit}
\end{equation}
The integrand is non-negative, so nothing cancels. Thus $\mathcal R_{\rm fact}\ge C_*\,e^{\pi B}$ with $C_*>0$ independent of $B$ and $c$, and by \eqref{e5.13} $\|D^{(1)}(f_B)Q^-(g_B)\vac\|\ge C_*\,e^{\pi B}/(\sqrt2\,c)$ for $c\ge2$.

\textbf{Uniformity on the band.} The same order bounds every state in the band. The kernel obeys $|K_s(t)|\le CB^2$. Apply the Cauchy--Schwarz inequality to the $y$-integral in \eqref{e5.17}, whose range is fixed, and change variables from $(p_v',\ell)$ to $(s,\ell)$. The sum over the outgoing graviton frequency becomes the convolution of the graviton and scalar thermal weights:
\begin{equation}
\int\!\frac{d\ell}{2\pi}\;w_-(\ell)\,\kappa(q-\ell)=\frac{(1+q^2)(4+q^2)}{960\pi^2}\,\kappa(q)\equiv(w_-\!*\kappa)(q).
\label{e5.19}
\end{equation}
This is the thermal weight of a chiral field of dimension three, because the correlators of dimensions two and one multiply in position space. Hence
\begin{equation}
\begin{aligned}
e^{-2\pi B}\,\mathcal R_{\rm fact}^2&\le\;C\,B^3\int\!\frac{ds}{2\pi}\,|g(s)|^2\,\sup_{|y|\le d_f}(w_-\!*\kappa)(s-B+y)\\
&\le\;C\,B^3\,\sup_{s,\,y}\frac{(w_-\!*\kappa)(s-B+y)}{w_-(s)},
\end{aligned}
\label{e5.20}
\end{equation}
where the second step uses $\int\frac{ds}{2\pi}w_-|g|^2=1$ and the supremum is over the band. For $s\ge B/2$ the numerator is bounded and $w_-(s)$ is of order $B^3$. For $s<B/2$ the thermal tail makes the numerator $O(B^5e^{-\pi B})$. In both cases the ratio is at most $C/B^3$, and for every normalized state in the band
\begin{equation}
\mathcal R_{\rm fact}\le C\,e^{\pi B} .
\label{eq:band-upper}
\end{equation}

\textbf{Finite central charge.} It remains to bound $\mathcal R_1$ in \eqref{e5.13}. In the $c=1$ boson the scalar is a product $j_Lj_R$ of a left- and a right-moving current, and the graviton is a pair of right-moving currents. The outgoing state $V_tQ^-_\ell\vac$ has a part with three right-moving currents and a part with one, in which $j_R$ has absorbed one current of the pair. The two are orthogonal. Bose symmetry among the three currents changes the factorized norm by at most a factor $\sqrt3$. The one-current part has frequency $m=s-b$ and amplitude
\begin{equation}
\begin{aligned}
\Phi_1(x,m)&=e^{\pi B}\sqrt{\kappa(m)}\int\!\frac{dy}{2\pi}\;f(x,y)\,g(m+b)\,\frac{\gamma_B\,e^{-\pi y}}{\sqrt{\kappa(b)}}\;\mathcal I(b,m+b),\\
\mathcal I(b,s)&=\int\!\frac{dt}{2\pi}\,H_k(t)\,\Xi(t),
\end{aligned}
\label{e5.21}
\end{equation}
with $\Xi(t)=(s+t)\,\kappa(b-t)+(b-t)\,\kappa(b-s-t)$. Because the cutoff is even, $H_k$ is odd, and $\Xi(t)$ can be replaced by $\Xi(t)-\Xi(0)$. The slope of $\kappa$ lies between zero and one, so $|\Xi'(t)|\le s+|s+t|+|b-t|\le5B+O(1)$, while $|t\,H_k(t)|\le24\pi b/(1+t^2)$. Therefore
\begin{equation}
|\mathcal I(b,s)|\;\le\;\big(5B+O(1)\big)\int\!\frac{dt}{2\pi}\,\frac{24\pi\,b}{1+t^2}\;\le\;CB^2 ,
\label{e5.22}
\end{equation}
with no dependence on the infrared cutoff, because the odd kernel removes the $1/t$ singularity. As in \eqref{e5.20}, the squared norm of the one-current part is at most $C\,e^{2\pi B}$. Hence $\mathcal R_1^2\le3\,\mathcal R_{\rm fact}^2+C\,e^{2\pi B}$, and \eqref{e5.13} gives $\|D^{(1)}(f_B)|\psi\rangle\|\le C\,e^{\pi B}/c$ for every normalized $|\psi\rangle$ in $\mathcal C_B$ and every $c\ge1$. Together with \eqref{eq:soft-limit} this is the second relation of \eqref{e5.16}.

\textbf{The linear rate.} For the bare mode the hard graviton is absorbed and a scalar leaves alone, with $p_v'=p_v+s$. The amplitude is
\begin{equation}
\Phi_0(x,p_v')=\frac{e^{\pi B}}{\sqrt c}\,\sqrt{\kappa(p_v')}\int\!\frac{dy}{2\pi}\;f(x,y)\,g(p_v'+b)\,\frac{b\,\gamma_B\,e^{-\pi y}}{\sqrt{\kappa(b)}} .
\label{e5.23}
\end{equation}
It is exact in $c$, because the two-point function fixes the norm of a one-particle state. The steps above give $\|D^{(0)}(f_B)|\psi\rangle\|\le C\,e^{\pi B}/(\sqrt c\,B)$. The state $g_B$ attains this order, since its integrand is positive and $b\,[\kappa(b)w_-(s)]^{-1/2}\simeq\sqrt{24\pi}/B$. This is the first relation of \eqref{e5.16}.

\textbf{Dependence on the band.} Suppose the dressing screens only an edge band $[B-d,B+d]$ around the deficit, with $\chi_B(t)=\chi_0(t-B)+\chi_0(t+B)$ and $\chi_0$ a fixed smooth even cutoff equal to one on $[-d,d]$. The cloud then contains no soft gravitons to release. For bounded $\ell$ the soft term in \eqref{e5.18} is absent and $BK_s(t)=-48\pi\,\chi_0(t-B)+O(B^{-1})$, so the amplitude loses three powers of $B$ relative to \eqref{eq:soft-limit}. The one-current part contributes at most $O(e^{\pi B}/c^{3/2})$ by \eqref{e5.22}. For $B\to\infty$ with $B=O(\ln c)$ this gives
\begin{equation}
\big\|D^{(1)}(f_B)\big|_{\mathcal C_B^{\rm edge}}\big\|\asymp\frac{e^{\pi B}}{c\,B^3},
\label{e5.24}
\end{equation}
where $\mathcal C_B^{\rm edge}$ contains the one-graviton states of the edge band. The error reaches order one at $B=[\ln c+3\ln\ln c+O(1)]/\pi$. \Cref{figure2}(b) compares the two bands. In both cases the leading coefficient of $\ln N$ in $\Lambda$ is $4/\pi$.

\textbf{The infrared restriction.} The cloud contains many very soft gravitons: \eqref{e5.18} grows as $1/\Pi(\ell)\simeq24\pi/\ell$, while $w_-(0)=1/(48\pi^2)$ is finite. If the cutoff turns on between $\varepsilon$ and $2\varepsilon$, the probability of releasing them grows as $\int_{2\varepsilon}d\ell/\ell^2$ and the norm as $\varepsilon^{-1/2}$. Extending the dressing through zero frequency requires a different prescription for soft gravitons.

\textbf{Other dimensions.} For general $h>0$ the scalar weight in \eqref{e5.17} becomes $\mu(p_v')/\mu(b)\asymp b^{1-2h}$ and the soft vertex in \eqref{e5.18} becomes $h\,b^2/\Pi(\ell)$. The same steps give $\|D^{(0)}\|\asymp e^{\pi B}/(\sqrt c\,B^h)$, and with \eqref{e5.13} the lower bound $\|D^{(1)}\|\ge C_*B^{1-h}e^{\pi B}/c$, which is also the rate of the factorized norm. The leading coefficients $2/\pi$ and $4/\pi$ are independent of $\Delta$ at this level. For the dressed mode the upper bound at finite $c$ is derived at $h=1$.

\subsection{Second-order dressing from the Virasoro commutator}\label{s5.5}

\begin{figure}[htbp]
\centering
\includegraphics{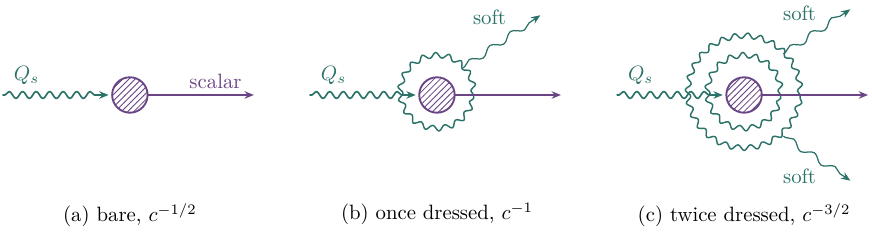}
\caption{Response of the scalar operator (hatched disk) to a hard graviton $Q_s$. Each stress dressing (wavy ring) absorbs the leading response and leaves a state with one more soft graviton, suppressed by a further $c^{-1/2}$.}\label{fig:dressing}
\end{figure}

The first dressing leaves a scalar and a graviton (\cref{fig:dressing}). A second stress insertion can absorb that graviton. A cloud of two gravitons meets a new consistency condition. It can absorb frequencies $r$ and $s$ in either order, or the two can first merge into one graviton of frequency $r+s$. The first dressing must therefore already screen the sums of frequencies in the band.

Let $\zeta_s=p_v+(1-h)s$ be the scalar--graviton vertex and $\int_r=\int dr/(2\pi)$. The incident frequencies lie in a band $I$ of positive frequencies, and the second dressing acts on a slightly wider positive interval $S$. Let $\chi_2$ be its smooth cutoff, equal to one on $I$ and zero outside $S$. The cutoff $\chi$ of the first dressing equals one on $S$ and on all sums $r+s$ with $r,s$ in $S$. For the growing band $I=[s_0,B+d]$ this extends $\chi$ to $2B+O(1)$, with a fixed lower edge. The estimates of \cref{s5.4} still hold, because the range of the cutoff grows only linearly in $B$.

We add an ordered product of two stress tensors. With $R=r+r'$,
\begin{equation}
\begin{aligned}
D^{(2)}_k &=D^{(1)}_k+\frac{1}{2c}\int_r\int_{r'} H^{(2)}_k(r,r')\,\mathcal B_k(r,r'),\\
\mathcal B_k(r,r')&=V_R Q_{-r}Q_{-r'}-\alpha_k Q^+_{-r'}Q^+_{-r}\mathcal O^F_{k_R},
\end{aligned}
\label{e5.25}
\end{equation}
with a kernel $H^{(2)}_k$ symmetric in its two frequencies. The wedge and past-cone pieces are the two terms of $V_R$ in \eqref{e5.5}, so each representative again keeps its region. Applying \eqref{e2.17} to each charge in turn, starting from the right, gives
\begin{equation}
V_tQ_\ell Q_{\ell'}\vac=\alpha_k e^{\pi(t+\ell+\ell')}Q^+_{\ell'}Q^+_\ell\mathcal O^F_{k_t}\vac .
\label{e5.26}
\end{equation}
In \eqref{e5.25} the exponent vanishes, so the quadratic term also annihilates the vacuum.

The incoming $Q_s$ can be absorbed by either stress tensor of the pair. Together the two absorptions give $c^{-1}\Pi(s)\int_r H^{(2)}_k(r,s)V_{r+s}Q_{-r}\vac$. The first dressing leaves $c^{-1}\int_r K_s(r+s)V_{r+s}Q_{-r}\vac$ by \eqref{e5.9}. The two cancel if
\begin{equation}
\Pi(s)H^{(2)}_k(r,s)=-K_s(r+s),\qquad s\in I,\quad r\in\mathbb R .
\label{e5.27}
\end{equation}
The kernel is symmetric, so the conditions at $s$ and at $r$ must agree. Substitution of \eqref{e5.11} gives, for $r,s\in S$,
\begin{equation}
\begin{aligned}
\Pi(r)K_s(r+s)-\Pi(s)K_r(r+s)
=(r-s)\big[\Pi(r+s)H_k(r+s)-\zeta_{r+s}\big].
\end{aligned}
\label{e5.28}
\end{equation}
This is the Jacobi identity
\begin{equation}
\big[[D^{(1)}_k,Q_s],Q_r\big]-\big[[D^{(1)}_k,Q_r],Q_s\big]=\big[D^{(1)}_k,[Q_s,Q_r]\big]
\label{eq:jacobi}
\end{equation}
at order $1/c$. The left-hand side compares the two orders of absorption, and the right-hand side is the response to the merged graviton. That response vanishes when the first dressing screens frequency $r+s$, which our choice of $\chi$ ensures. With a cutoff just above $I$ it is nonzero, and no symmetric kernel solves \eqref{e5.27}. For example, at $h=1$, $p_v=-4$, $r=1.5$ and $s=4$ a first kernel that vanishes above frequency $5$ leaves $-10$ on the right of \eqref{e5.28}.

An explicit smooth kernel follows. Define $\bar H_k(r,s)=-K_s(r+s)/\Pi(s)$ for $s$ in $S$, and set
\begin{equation}
\begin{aligned}
H^{(2)}_k(r,s)={}\chi_2(s)\big[1-\tfrac12\chi_2(r)\big]\bar H_k(r,s)
+\chi_2(r)\big[1-\tfrac12\chi_2(s)\big]\bar H_k(s,r),
\end{aligned}
\label{e5.29}
\end{equation}
where a term is zero when its prefactor $\chi_2$ vanishes. For $s$ in $I$, either $\chi_2(r)=0$ or $\bar H_k(r,s)=\bar H_k(s,r)$ by \eqref{e5.28}. In both cases \eqref{e5.29} solves \eqref{e5.27} for every real $r$.

The remaining terms of the commutator give the entire residual,
\begin{equation}
\begin{aligned}
D^{(2)}_kQ_s\vac&=\frac{1}{2c^{3/2}}\int_r\int_{r'} H^{(2)}_k(r,r')\big\{
 (s+r)V_R Q_{s-r}Q_{-r'}\\
 &+(s+r')V_R Q_{-r}Q_{s-r'}
 -(\zeta_s+R)V_{R+s}Q_{-r}Q_{-r'}\big\}\vac .
\end{aligned}
\label{e5.30}
\end{equation}
In the first two terms the incoming graviton scatters off one graviton of the cloud, and in the third it scatters off the scalar. The identity is exact in $c$. Like \eqref{e5.9}, the residual is a commutator $[D^{(n)}_k,Q_s]$ acting on the vacuum, so the power $c^{-(n+1)/2}$ persists on states with any fixed number of band gravitons. The norm estimates of \cref{s5.6} are for one-graviton states. By \eqref{e5.26}, all three terms carry the \emph{same} Boltzmann factor on the future cone,
\begin{equation}
e^{\pi(R+s-r-r')}=e^{\pi s}.
\label{e5.31}
\end{equation}
The gravitons of the cloud can each have frequencies of order the depth. They are emitted and absorbed inside the operator, so only the one external graviton pays a Boltzmann factor, and the estimate extends to a band that grows with $B$.

\subsection{Two soft gravitons and the threshold after the second dressing}\label{s5.6}

\textbf{Uniformity at a moving band edge.} At $h=1$ the second dressing controls the whole band of one-graviton packets. Uniformly in $c\ge1$,
\begin{equation}
\left\|D^{(2)}(f_B)\big|_{\mathcal C_B}\right\|\le \frac{\mathrm{poly}(B)}{c^{3/2}}\, e^{\pi B}.
\label{e5.32}
\end{equation}
The sharp power of $B$ is found below.

To derive \eqref{e5.32}, fix the packet offsets $x,y$ and the incident frequency $s$. The outgoing right-moving boost charge is $m=s-b$. In each term of the residual, \eqref{e5.26} moves the two stress tensors to $x^->0$, where they carry frequencies $\ell_1,\ell_2$. After extracting $\alpha_k e^{\pi s}$, the remaining state is an integral of $Q^+_{\ell_1}Q^+_{\ell_2}\mathcal O^F_{(p_u,m-\ell_1-\ell_2)}\vac$. The frequencies are of order $B$ and the kernel is polynomially bounded in $B$. We bound the norm at fixed outgoing charges.

Its square is a polynomial of degree at most two in $1/c$, because the four stress insertions contribute $c^{-2}$ and at most two graviton propagators, each proportional to $c$, can form. The values at $c=1,2,3$ fix its three coefficients. At $h=1$ these cases are realized by one, two or three free bosons with $\mathcal O=j_{1,L}j_{1,R}$ built from the first one, so a polynomial bound in these theories suffices. There the norm is a sum of Wick contractions of ten right-moving currents, five in the state and five in its conjugate. Each propagator carries a frequency $q$ with thermal weight at most $C(1+|q|)\exp[-2\pi(-q)_+]$. Between any two successive insertions the frequencies carried across sum to a partial sum of the external ones, of order $B$. Negative frequencies are Boltzmann suppressed, and they bound the positive ones: $\sum|q|\le C\big(1+B+\sum(-q)_+\big)$, summed over propagators. The frequency integrals are therefore polynomially bounded in $B$.

Disconnected contractions impose separate frequency constraints. The integrations over $\ell_1,\ell_2$ and their conjugates use up all of them except overall charge conservation. A combination of constraints that does not involve the integration variables must weight the three insertions of the state equally, since their frequencies sum to $m$, and likewise in the conjugate. Five is odd, so at least one propagator joins the state to its conjugate and the two weights coincide. The norm at fixed outgoing charges is thus polynomially bounded, uniformly in $s$ and $c\ge1$.

Finally, the packet components at fixed $x,m$ add over $y$, and the Cauchy--Schwarz inequality on this fixed interval costs only a constant. With $e^{\pi s}\le e^{\pi(B+d)}$ and $|\alpha_k|\le\mathrm{poly}(B)$ this gives \eqref{e5.32}. The two representatives therefore agree throughout the band when $B\le(3/2-\epsilon)\ln c/\pi$ for any fixed $0<\epsilon<3/2$. In terms of $\Lambda=2B$ and $c\sim N^2$, the coefficient of $\ln N$ increases from $4/\pi$ to $6/\pi$.

\textbf{Two soft gravitons.} At $h=1$ the leading part of the residual \eqref{e5.30} has a definite sign. Consider an outgoing scalar with two soft gravitons of frequencies $-r_1,-r_2$, where $r_1,r_2$ lie in disjoint fixed intervals above $s_0$. Take the incident packet $g_B(s)=f_1(s-B+s_1)/\sqrt{w_-(s)}$, with a fixed shift $s_1$ large enough that $s$, $s+r_1$, $s+r_2$ and $s+r_1+r_2$ all stay in the band. The three terms of \eqref{e5.30} contribute at $(r,r')=(s+r_1,r_2)$, $(r_1,s+r_2)$ and $(r_1,r_2)$. The amplitude, symmetric in $r_1,r_2$ and with $1/(2c^{3/2})$ left outside, is
\begin{equation}
\begin{aligned}
 \mathcal M_s(r_1,r_2)={}&-(p_v+r_1+r_2)H^{(2)}_k(r_1,r_2)\\
 &+(2s+r_1)H^{(2)}_k(s+r_1,r_2)+(2s+r_2)H^{(2)}_k(s+r_2,r_1).
\end{aligned}
\label{e5.33}
\end{equation}

The cancellation condition \eqref{e5.27} gives $H^{(2)}_k(r_1,r_2)=B^2/[\Pi(r_1)\Pi(r_2)]+O(B)$, since $H_k(r_2)=-b/\Pi(r_2)$ and $b=B+O(1)$. The mixed terms are small, $H^{(2)}_k(s+r_1,r_2)=O(B^{-1})$, because $K_{s+r_1}(s+r_1+r_2)=O(B^2)$ and $\Pi(s+r_1)\asymp B^3$. Consequently $\mathcal M_s(r_1,r_2)=B^3/[\Pi(r_1)\Pi(r_2)]+O(B^2)$. Physically, the hard graviton is absorbed by the scalar, and the cloud releases both of its soft gravitons.

The scalar leaves with $p_v'=p_v+s+r_1+r_2=O(1)$. By \eqref{e5.26} the three outgoing thermal weights combine to $e^{\pi b}$, since the total right-moving frequency is $p_v+s$, and the Boltzmann suppression of the two soft gravitons is independent of $B$. The normalizations supply $[w_-(s)\kappa(b)]^{-1/2}\asymp B^{-2}$. As in \eqref{e5.17}, the packet components add with a common phase. If $\mathcal N_0$ denotes the leading term of $c^3\|D^{(2)}(f_B)Q(g_B)\vac\|^2$ at large $c$, this two-graviton final state alone gives $\mathcal N_0\ge C_* B^2e^{2\pi B}$.

At finite $c$ the full norm is $\mathcal N_0+\mathcal N_1/c+\mathcal N_2/c^2$. The bound \eqref{e5.32} at $c=1,2,3$ gives $|\mathcal N_1|+|\mathcal N_2|\le\mathrm{poly}(B)\,e^{2\pi B}$, so the corrections are negligible for $B\to\infty$ with $B\le a_0\ln c$ at any fixed $a_0$. Thus
\begin{equation}
\|D^{(2)}(f_B)|_{\mathcal C_B}\|\ \ge\ C_*\,B e^{\pi B}/c^{3/2}
 \qquad (B=O(\ln c)).
\label{e5.34}
\end{equation}

\textbf{The power multiplying the exponential.} At leading order the gravitons are free and independent of the scalar, and the final state contains either two gravitons or none. Let $\varrho(t)=(1+|t|)^{-3}$. The kernel of the second dressing obeys
\begin{equation}
\begin{aligned}
|H^{(2)}_k(r,r')|&\le CB^2\big\{\varrho(r)\varrho(r')+\varrho(r+r')[\varrho(r)+\varrho(r')]\big\},\\
|H^{(2)}_k(\ell,-\ell)|&\le CB^2\varrho(\ell)^2 .
\end{aligned}
\label{eq:kernel-bounds}
\end{equation}
These follow from $|H_k(t)|\le CB\varrho(t)$ and $|\Pi(s)|^{-1}\le C\varrho(s)$ in \eqref{e5.29}, with $H_k(0)=0$ for the second line. The vertices in the residual are at most $CB$, so the two-graviton amplitude carries a kernel bounded by $CB^3$. Its thermal weights, integrated at fixed $m=s-b$, give $(w_-*w_-*\kappa)(m)$, the thermal weight of a chiral field of weight five. As in \eqref{e5.20}, the squared norm is bounded by $Ce^{2\pi B}B^5\sup_{s,y}(w_-*w_-*\kappa)(s-b)/w_-(s)$, and the supremum is $O(B^{-3})$ by the same comparison above and below $s=B/2$. The two-graviton part is therefore $O(B^2e^{2\pi B})$.

In the part without gravitons the two outgoing stress tensors contract at opposite frequencies $\ell,-\ell$, with a weight of at most $C(1+|\ell|)^3$. The term with $H^{(2)}_k(\ell,-\ell)$ integrates to $O(B^3)$ including its vertex. Each mixed term contains $H^{(2)}_k(s\pm\ell,\mp\ell)$. After division by $CB^3$ its weighted integral is bounded by
\begin{equation}
\int_{|\ell|\le CB}d\ell\,(1+|\ell|)^3\{\varrho(\ell)\varrho(s\pm\ell)+\varrho(s)[\varrho(\ell)+\varrho(s\pm\ell)]\}\le C[1+B \varrho(s)],
\label{eq:contraction-bound}
\end{equation}
where the shifted term uses $(1+|\ell|)^3\le C[(1+s)^3+(1+|s\pm\ell|)^3]$. The contracted coefficient is thus $O(B^3)$ for $s\ge B/2$, and the scalar weight $\kappa(s-b)$ suppresses smaller $s$. The squared norm is again $O(B^2e^{2\pi B})$. With \eqref{e5.34} this yields
\begin{equation}
\left\|D^{(2)}(f_B)\big|_{\mathcal C_B}\right\|\asymp \frac{B e^{\pi B}}{c^{3/2}},\qquad B\longrightarrow\infty,\quad B=O(\ln c).
\label{e5.35}
\end{equation}
The order-one depth is $\Lambda=[3\ln c-2\ln\ln c+O(1)]/\pi$. The second soft graviton supplies one more factor of $B$ than at first order, which moves the threshold to slightly smaller depth.

\textbf{Removing the one-particle term.} The part without gravitons is a graviton emitted and reabsorbed by the cloud, a correction to the scalar--graviton vertex. At leading order it is $c^{-3/2}\mathcal Z_k(s)V_s\vac$ with
\begin{equation}
\begin{aligned}
\mathcal Z_k(s)=\tfrac12\int_\ell w_-(-\ell)\big[&(2s-\ell)H^{(2)}_k(s-\ell,\ell)+(2s+\ell)H^{(2)}_k(-\ell,s+\ell)-\zeta_sH^{(2)}_k(-\ell,\ell)\big].
\end{aligned}
\label{eq:zk}
\end{equation}
Its size depends on the cutoff $\chi_2$ in \eqref{e5.29}, and it can exceed the two-graviton amplitude by more than an order of magnitude (\cref{figure4}). Like the bare vertex, it is cancelled by a one-graviton dressing: shift $H_k\to H_k+c^{-1}\delta H_k$ with $\delta H_k=-\chi_2\mathcal Z_k/\Pi$, keeping $H^{(2)}_k$ fixed. The vacuum is still annihilated, and the other terms change at $O(c^{-2})$. The rate \eqref{e5.35} is unchanged, and its leading coefficient is then carried by a scalar and two gravitons alone.

\textbf{The Hermitian operators.} The physical operators also contain the annihilation part $D^{(n)\dagger}$, whose response is far smaller at the depths of the walls. The second matching condition gives $V_t^\dagger\vac=\alpha_k^*e^{-\pi t}(\mathcal O^F_{k_t})^\dagger\vac$. With \eqref{e2.17}, the adjoint of each bracket in \eqref{e5.8} and \eqref{e5.25} annihilates the vacuum, so $D^{(n)\dagger}_kQ_s\vac=[D^{(n)\dagger}_k,Q_s]\vac$. Every term is a product of charges acting on some $V_t^\dagger\vac$, with total right-moving charge $b+s>0$. Rewriting it with all right-moving factors on $x^->0$ costs $e^{\pi s}$. Reflecting them back to $x^-<0$ in reverse order gives $e^{-\pi(b+s)}$. The left-moving frequency $-p_u$ gives $e^{-\pi p_u}$. Both reflections are exact at every $c$. At $h=1$ the bound on Wick contractions used for \eqref{e5.32} applies to the reflected product, and for $n=0,1,2$
\begin{equation}
\big\|D^{(n)}(f_B)^\dagger\big|_{\mathcal C_B}\big\|\le \mathrm{poly}(B)\,e^{-2\pi B}.
\label{eq:adjoint}
\end{equation}
The creation and annihilation parts change the left-moving frequency in opposite directions, so their final states are orthogonal and \eqref{e5.16} holds for $D^{(n)}+D^{(n)\dagger}$ with $n=0,1$. For $n=2$ the annihilation part is $e^{-2\pi B}/c$ up to powers of $B$. The rate \eqref{e5.35} therefore holds for $D^{(2)}+D^{(2)\dagger}$ when $a_1\ln c\le B=O(\ln c)$ with any fixed $a_1>1/(6\pi)$, and this range includes the order-one depth when $a_1<3/(2\pi)$. Along $B=a\ln c$ with $0<a<1/(6\pi)$ the annihilation part is the larger one.

\subsection{Comparison with gravitational dressings of bulk points}\label{s5.7}

Earlier constructions dress a point in the bulk \cite{r16,r17,r18}. The factor $1/\Pi(r)$ in \eqref{e5.7} has a discrete analogue in the sum over Virasoro descendants in eq.~(3.5) of ref.~\cite{r16}. The Fefferman--Graham proto-field fixes a location through the bulk primary conditions \cite{r17}, and other anchored dressings give different boundary responses \cite{r18,r56,r64,r65}. Here the dressing is fixed by the band of graviton frequencies it must screen. At leading order all these operators create the same Rindler mode.

No other choice of kernel in the one-graviton dressing \eqref{e5.8} improves the growth $e^{\pi B}/c$ once the band is screened. To derive this, take a soft outgoing graviton of frequency $\ell=-r$ in \eqref{e5.17}, with $r$ in a fixed interval above $s_0$, and centre the incident packet at $B-s_1$ so that $s$ and $s+r$ stay in the band. The cancellation then fixes both $H_k(r)$ and $H_k(s+r)$. At $h=1$ the leading kernel is $-B^2/\Pi(r)$ and $w_-(-r)>0$, which gives a lower bound of the same order for every kernel outside the band. The second stress tensor in \eqref{e5.25} removes this obstruction.

\section{\texorpdfstring{Scalar and graviton responses at $\Delta=2$}{Scalar and graviton responses at Delta = 2}}\label{s6}

At $\Delta=2$ the thermal weights are elementary functions and the leading amplitudes of \cref{s5} reduce to low-dimensional integrals.

\subsection{Thermal spectra and the one-graviton crossover}\label{s6.1}

The operator $\mathcal O_M$ in \cref{s2.1} and the free-boson model in \cref{s6.5} realize $\Delta=2$. Here $|\Gamma(1+ip)|^2=\pi p/\sinh\pi p$ and \eqref{e2.6} becomes $\mu(p)=\kappa(p)/\sqrt2=\frac{p}{\sqrt2}\,[1+n_{\rm B}(p)]$ with the Bose factor $n_{\rm B}(p)=(e^{2\pi p}-1)^{-1}$ at the Unruh temperature. For a deep mode,
\begin{equation}
\begin{aligned}
\rho_W&=\tfrac12\,p_u|p_v|\,\big[n_{\rm B}(|p_v|)-n_{\rm B}(p_u)\big],\\
\rho_F&=\tfrac12\,p_u|p_v|\,\big[1+n_{\rm B}(|p_v|)+n_{\rm B}(p_u)\big],\\
\Big|\frac{\beta_k}{\alpha_k}\Big|&=\frac{\sinh\pi|p_v|}{\sinh\pi p_u}.
\end{aligned}
\label{e6.1}
\end{equation}
The wedge sees the exponentially small difference of two thermal occupations. The cone sees their sum plus the vacuum term. \Cref{figure1}(a) shows both densities at $\omega=5$. The graviton mismatch \eqref{e5.3} reduces to
\begin{equation}
\begin{aligned}
\frac{\sqrt c\,\mathcal E_1(b,s)}{|\alpha_k\gamma_{F}|}=b\,e^{\pi b}\sqrt{\frac{\kappa(s-b)}{\kappa(b)}},\quad
|\alpha_k\gamma_{F}|=\frac{1-e^{-2\pi(b+\omega)}}{\big(1-e^{-2\pi(2b+\omega)}\big)\sqrt{1-e^{-2\pi\omega}}},
\end{aligned}
\label{e6.2}
\end{equation}
as plotted in \cref{figure1}(b). The scalar leaves with right-moving frequency $s-b$ and the thermal weight $\kappa(s-b)$, which is exponentially small until the graviton covers the deficit. The first relation tends to $\sqrt{b/(2\pi)}\,e^{\pi b}$ for $s=b\to\infty$ and to $b\,e^{\pi s}$ for $b\gg s$.

For $(\omega,\lambda)=(5,10)$, the densities are $\rho_W=1.41283\times10^{-6}$ and $\rho_F=9.37500$. The corresponding amplification factors $\rho_W^{-1/2}$ and $\rho_F^{-1/2}$ are $841.31$ and $0.32660$. At fixed $\omega=5$ the wedge amplification crosses $10^3$ at $\Lambda=5.12$ and $10^6$ at $9.81$.

\subsection{Evanescent modes in the scalar three-point function}\label{s6.2}

For $\Delta=2$ each chiral half of the rescaled three-point function is a product of three thermal propagators $[2i\sinh(\cdot/2)]^{-1}$. With $v_1\to v_1-i\epsilon$ and $v_2\to v_2+i\epsilon$ for the operator ordering, and likewise for $u$, the transform in the middle position is
\begin{equation}
\begin{aligned}
\mathcal V(p;v_1,v_2)&\equiv\frac i8\int dv\,\frac{e^{-ipv}}{\sinh\frac{v_1-v}{2}\,\sinh\frac{v-v_2}{2}\,\sinh\frac{v_1-v_2}{2}}
\\
&=-\frac{\pi}{2\sinh^2\!\frac{v_1-v_2}{2}}\Big[\big(1+n_{\rm B}(p)\big)e^{-ipv_1}-n_{\rm B}(p)\,e^{-ipv_2}\Big].
\end{aligned}
\label{e6.3}
\end{equation}
This is stimulated emission and absorption in the Unruh bath. The middle operator exchanges chiral frequency $p$ either with the outgoing insertion, with weight $1+n_{\rm B}(p)$, or with the incoming one, with weight $-n_{\rm B}(p)$. For $p\to-\infty$ the incoming insertion supplies the frequency with unit weight, free of the Boltzmann factor that suppresses the two-point function. A cubic interaction can thus deliver the missing momentum directly.

For a deep mode and $u_{12}=u_1-u_2$, $v_{12}=v_1-v_2$, with $Z_2$ the constant of \eqref{e2.5} at $\Delta=2$, we obtain
\begin{equation}
\begin{aligned}
\langle\Omega|\,\mathcal O^W(u_1,v_1)\,a^\dagger_{W,k}\,\mathcal O^W(u_2,v_2)\,\vac
&=\frac{Z_2 C_{\mathcal{OOO}}}{\sqrt{\rho_W}}\,\mathcal V(p_u;u_1,u_2)\,\mathcal V(p_v;v_1,v_2)
\\
&\simeq\;\frac{\pi^2 Z_2 C_{\mathcal{OOO}}\;e^{-i(p_uu_1+p_vv_2)}}{4\sqrt{\rho_W}\sinh^2\!\frac{u_{12}}{2}\,\sinh^2\!\frac{v_{12}}{2}}.
\end{aligned}
\label{e6.4}
\end{equation}
At fixed $\omega$ and generic separated points, the modulus scales as $N^{-1}e^{\pi\Lambda/2}/\Lambda$ for $C_{\mathcal{OOO}}\ne0$, with the exponential in \eqref{e1.1}. The corresponding matrix element of the cone representative is of order $\mathrm{poly}(\Lambda)/N$. The double-trace tower that restores bulk microcausality \cite{r14} is subleading at the boundary and leaves the extrapolated three-point coefficient unchanged. The growth therefore survives both this tower and the stress dressing of \cref{s5}.

\subsection{Energy content of the probe and the scalar response at large depth}\label{s6.3}

Point insertions carry arbitrarily high frequencies. For smeared insertions the growth depends on how much energy the probe contains. Smear both insertions over Rindler time $u=v=t_R$ with real even profiles $g_{\rm bra},g_{\rm ket}$ that create unit-norm states, and let $\hat g(\nu)=\int dt_R\,e^{-i\nu t_R}g(t_R)$. At fixed $\omega$ the matrix element $M_b$ of $a^\dagger_{W,k}$ follows from \eqref{e6.3},
\begin{equation}
\frac{M_b}{C_{\mathcal{OOO}}}=\frac{32\pi^4 Z_2}{\sqrt{\rho_W}}\sum_{i=1}^4 \mathsf n_i\int\!\frac{dq}{2\pi}\,w_-(q)\,\hat g_{\rm bra}(\nu_i+q)\,\hat g_{\rm ket}(\nu_i'-q).
\label{e6.6}
\end{equation}
The weight $w_-$ of \eqref{eq:thermal-weights} appears because the prefactors $\sinh^{-2}$ of the two chiralities combine into the correlator of a chiral field of dimension two. Expanding the brackets in \eqref{e6.3} gives the frequency pairs $(\nu_i,\nu_i')=(\omega,0),(p_u,-b),(-b,p_u),(0,\omega)$ with occupation factors $\mathsf n_i=-(1+n_{\rm B}(p_u))n_{\rm B}(b)$, $(1+n_{\rm B}(p_u))(1+n_{\rm B}(b))$, $n_{\rm B}(p_u)n_{\rm B}(b)$, $-n_{\rm B}(p_u)(1+n_{\rm B}(b))$, respectively. Only the second is free of Boltzmann suppression.

In this term the ket must supply the deficit $b$, either directly from its high-frequency tail or by exchanging the frequency $q$ with the thermal bath. For equal spectra proportional to $e^{-\eta|\nu|/2}$, the exponential cost on $-b\le q\le0$ is $\eta(b+\omega/2)+(2\pi-\eta)|q|$. The tail is cheaper for $\eta<2\pi$, with $q=0$, and the bath is cheaper for $\eta>2\pi$, with $q=-b$. Gaussian spectra always use the bath, $q=-b+O(1)$. Thus
\begin{equation}
\lim_{b\to\infty}\frac1b\ln\left|\frac{M_b}{C_{\mathcal{OOO}}}\right|=
 \begin{cases}
   \pi-\min(\eta,2\pi),&\eta>0 \quad\text{(equal exponential spectra)},\\
   -\pi,&\text{equal fixed-width Gaussian spectra}.
 \end{cases}
\label{e6.7}
\end{equation}
The response grows with depth only for probes with a strong enough high-frequency tail, $\eta<\pi$. The amplification $\rho_W^{-1/2}$ supplies an algebraic factor $1/\sqrt{b(b+\omega)}$, and the thermal weight $w_-$ adds $b^3$ when the bath provides the frequency. \Cref{figure3} shows the finite-depth behaviour.

\subsection{Numerical tests with sharp modes and wave packets}\label{s6.5}

We use $M$ free bosons with currents $j_i$, $c=M$, $T=\tfrac12\sum_i{:}j_i^2{:}$, and $\mathcal O=M^{-1/2}\sum_i j_{i,L}j_{i,R}$. The gravitational response at $h=1$ is then exact at finite $c$. In sharp-mode amplitudes we divide out the momentum delta function, and for a unit incoming graviton also $\sqrt{w_-(s)}$. For packets we first sum the amplitudes with the same outgoing momenta and then integrate their squared modulus. Frequencies and depths are in units of inverse Rindler time.

On the vacuum the right-moving current creates a quantum of frequency $q$ with amplitude $[2\pi\kappa(q)]^{1/2}$ on $x^-<0$ and $-e^{-\pi q}[2\pi\kappa(q)]^{1/2}$ on $x^->0$. In terms of its modes $j^\mp_{i,q}$ on the two half-lines,
\begin{equation}
Q_s^\mp=\frac{1}{4\pi\sqrt c}\sum_{i=1}^M\int\!\frac{dq}{2\pi}\,{:}j^\mp_{i,q}\,j^\mp_{i,s-q}{:}\ .
\label{eq:sugawara}
\end{equation}
The final states of the first dressing contain one or three right-moving currents, and those of the second up to five.

Let $m=s-b$, $\bar K(q)=K_s(b+q)$, $\mathcal I=\mathcal I(b,s)$ from \eqref{e5.21}. The three outgoing currents share the frequency $m$ with thermal measure $[dq\,dq']_m=dq\,dq'\,\kappa(q)\kappa(q')\kappa(m-q-q')/(2\pi)^2$. The finite-$c$ norm density is
\begin{equation}
\begin{aligned}
\frac{c^2\kappa(b)e^{-2\pi b}}{\gamma_B^2}\,\|D^{(1)}_kQ_s\vac\|_{\rm dens}^2
={}\tfrac12\int [dq\,dq']_m\,\bar K(q)^2
+\frac1c\int [dq\,dq']_m\,\bar K(q)\bar K(q')+\frac{\kappa(m)}{c}|\mathcal I|^2 .
\end{aligned}
\label{e6.10}
\end{equation}
The first term is the factorized scalar--graviton weight, the second is Bose exchange among the three currents and the third is the one-current weight. They follow by squaring $[\bar K(q)+\bar K(q')+\bar K(m-q-q')]/\sqrt{3!}$ in the one-boson theory and applying \eqref{e5.13}.

To specify the cutoff, set $\vartheta(x)=0$ for $x\le0$, $\vartheta(x)=1$ for $x\ge1$, and $\vartheta(x)=[1+\exp(1/x-1/(1-x))]^{-1}$ between them. A plateau $[t_-,t_+]$ with lower and upper taper widths $\delta_-,\delta_+$ means $\chi(t)=\vartheta((t-t_-+\delta_-)/\delta_-)\vartheta((t_++\delta_+-t)/\delta_+)$. For an even cutoff replace $t$ by $|t|$. The fixed-frequency test uses $(\omega,s,c)=(2,6,10^6)$ and the positive plateau $[5,7]$ with unit tapers. The finite-$c$ test uses $s=b$, the even plateau $[1,b+0.2]$, and taper widths $(0.5,1)$. The packet test uses $\omega_0=1$, $d=0.2$, and $f(x,y)=f_1(x)f_1(y)$, $g_B(s)=f_1(s-B)/\sqrt{w_-(s)}$, where $f_1(x)$ is proportional to $\exp[-1/(1-x^2/d^2)]$ for $|x|<d$, vanishes elsewhere, and has squared norm one with measure $dx/(2\pi)$. The broad even plateau is $[1,B+d]$ with taper widths $(0.5,1)$. The edge even plateau is $[B-d,B+d]$ with unit tapers.

\begin{table}[htbp]
\centering
\begin{tabular}{@{}lrrr@{}}
\toprule
 & \multicolumn{2}{c}{Once dressed} & Twice dressed \\
\cmidrule(lr){2-3}\cmidrule(l){4-4}
$b$ & Bose exchange & One-current state & Total$\,/\,b^2$ \\
\midrule
4 & $-0.512$ & 1747 & 398 \\
8 & $-0.584$ & 1660 & 521 \\
16 & $-0.596$ & 1580 & 572 \\
32 & $-0.599$ & 1490 & 603 \\
\bottomrule
\end{tabular}
\caption{Coefficients of $1/c$ in the squared norm of the dressed modes, relative to the leading term, at $s=b$. Once dressed: last two terms of \eqref{e6.10}. Twice dressed: from \eqref{e5.30} with the shift $\delta H_k$ and $d_2=1$.}\label{table1}
\end{table}

\begin{figure}[htbp]
\centering
\includegraphics[width=\linewidth]{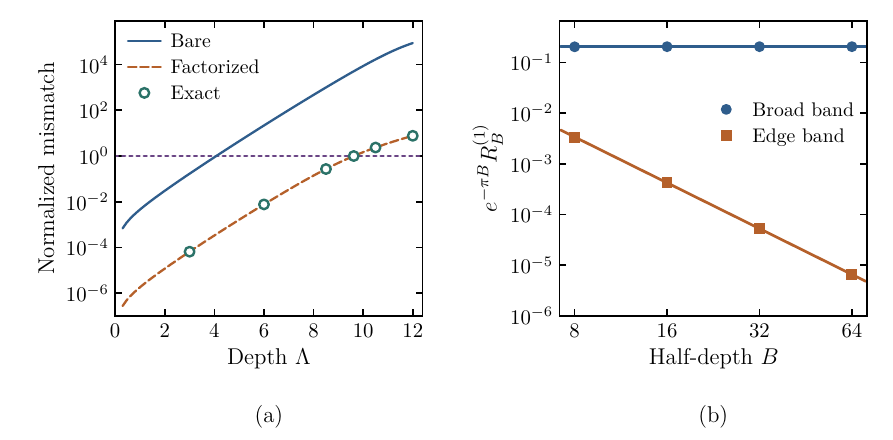}
\caption{Effect of the first dressing. (a) Mismatch on a unit sharp graviton at $(\omega,s,c)=(2,6,10^6)$. Circles include Bose exchange and the one-current contraction. (b) Packet amplitudes for a screened broad or edge band, at $\omega_0=1$ and $d=0.2$. Lines are the limits in \cref{table2}.}\label{figure2}
\end{figure}

\textbf{Finite central charge at first order.} \Cref{table1} evaluates the $1/c$ terms of \eqref{e5.13} at increasing depth. Both corrections stay bounded, as \eqref{e5.22} requires, so gravitational interactions leave the rate $e^{\pi B}/c$ intact at every depth. The one-current coefficient is large for a physical reason. A scalar that leaves alone pays no Boltzmann factor, while each graviton released by the cloud has a frequency above the infrared edge $s_0=1$ and is thermally suppressed. Lowering the edge to $0.5$ and $0.25$ at $b=16$ reduces the coefficient from $1580$ to $148$ and $37$. For $s_0=1$ the factorized amplitude is accurate once $c\gg10^3$.

For the unit incoming graviton in \cref{figure2}(a), the bare mismatch reaches unity at $\Lambda=4.07648$. The dressed crossing from \eqref{e6.10} is $9.62017$, lower than the factorized crossing by $1.2\times10^{-6}$. Increasing the quadrature order from 12 to 36 leaves both displayed depths unchanged.

\textbf{Packet amplitudes and their limits.} For the packets we take $m=p_v'+\ell\in[-2d,2d]$, integrate $y$ over the overlap of the packet supports, and split the output integral at the taper transitions. We use order-48 Gauss--Legendre quadrature on each subinterval with $|\ell|\le12$. Raising the order to 64 changed the entries of \cref{table2} by less than $2\times10^{-11}$ in relative size. At $B=16$ extending $|\ell|\le8$ to $|\ell|\le12$ at order 36 changed both dressed coefficients by less than $7\times10^{-12}$ in relative size.

\begin{table}[htbp]
\centering
\begin{tabular}{@{}lrrr@{}}
\toprule
$B$ & $B e^{-\pi B}R^{(0)}_B$ & $e^{-\pi B}R^{(1)}_B$ (broad) & $B^3 e^{-\pi B}R^{(1)}_B$ (edge) \\
\midrule
8 & 0.64186 & 0.20227 & 1.70594 \\
16 & 0.64596 & 0.20350 & 1.72212 \\
32 & 0.64711 & 0.20366 & 1.72665 \\
64 & 0.64745 & 0.20368 & 1.72802 \\
\midrule
$\infty$ & 0.64764 & 0.20369 & 1.72880 \\
\bottomrule
\end{tabular}
\caption{Packet amplitudes at $\omega_0=1$ and $d=0.2$: the bare mismatch $R^{(0)}_B$ in units of $c^{-1/2}$ and the factorized dressed mismatch $R^{(1)}_B=\mathcal R_{\rm fact}$ in units of $c^{-1}$. The last row uses the limiting integrands.}\label{table2}
\end{table}

The last row of \cref{table2} integrates the limiting amplitudes of \cref{s5.4} directly. For the broad band this is \eqref{eq:soft-limit} with the cutoff factor $\chi_B(\ell)$ and all $\ell$ included. For the edge band the kernel is $BK_s(t)=-48\pi\,\chi_0(t-B)$, and the bare amplitude follows from \eqref{e5.23} in the same way. At $B=64$ the finite-depth entries lie within $5\times10^{-4}$ of these limits in relative size, which confirms the powers $B^{-1}$, $B^0$ and $B^{-3}$ together with their coefficients.

\textbf{Soft gravitons.} For a sharp mode at $b=s=12$, $\omega=1$, we moved the lower transition of the even cutoff to $[\varepsilon,2\varepsilon]$, keeping the upper plateau edge at $12.2$ with a unit taper. Four halvings of $\varepsilon$ from $0.5$ raised the normalized factorized coefficient by successive factors $4.19,2.26,1.74,1.56$. With geometric quadrature subdivisions through the transition the next five ratios were $1.481,1.447,1.430,1.422,1.418$, approaching the $\sqrt{2}$ expected for a squared amplitude proportional to $\varepsilon^{-1}$.

\begin{figure}[htbp]
\centering
\includegraphics[width=0.8\linewidth]{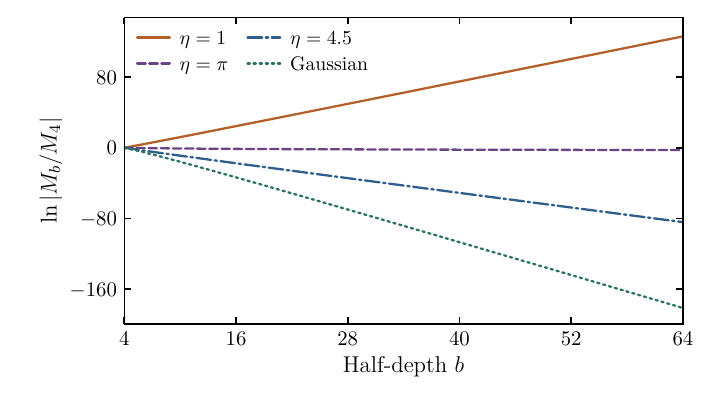}
\caption{Scalar matrix element at $\omega=2$ relative to its value at $b=4$. Both insertions have the spectrum $e^{-\eta|\nu|/2}$ or a unit-width Gaussian.}\label{figure3}
\end{figure}

\textbf{Scalar probes.} The free-boson bilinear has $C_{\mathcal{OOO}}=0$ by Wick contraction. The scalar ratio in \cref{figure3} applies to primaries with $C_{\mathcal{OOO}}\ne0$, such as $\mathcal O_M$ in \cref{s2.1}. For $\omega=2$ we sum the four signed terms in \eqref{e6.6}, normalize at $b=4$ and fit $\ln|M_b/M_4|$ by least squares at the 17 integer depths from 48 through 64. The slopes for $\eta=1,\pi,4.5$ are $2.1240,-0.0176,-1.3760$. The unit-width Gaussian gives $-3.1033$. The corresponding limiting slopes are $2.1416,0,-1.3584,-3.1416$. The three exponential profiles share the same offset $-0.0176$, which is the slope of the algebraic factor $1/\sqrt{b(b+\omega)}$ of \cref{s6.3} over the fitted depths. For the Gaussian the additional $b^3$ gives $0.036$, close to the measured offset $0.038$.

\textbf{Second dressing.} Set $p_v=-B$, $s=B-5$ and two soft gravitons with $r_1=1.2$ and $r_2=1.7$. The combination $\Pi(r_1)\Pi(r_2)\mathcal M_s(r_1,r_2)/B^3$ of \eqref{e5.33} takes the values $0.78909,0.88998,0.94423,0.97196$ for $B=16,32,64,128$, approaching unity.

\begin{figure}[htbp]
\centering
\includegraphics[width=0.8\linewidth]{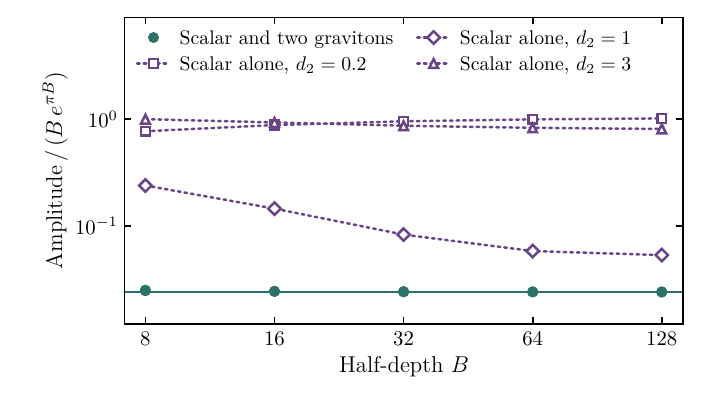}
\caption{Leading second-order residual by final state for the packet of \cref{table2}. Filled circles: a scalar and two gravitons, with the large-depth limit (line). Open symbols: the scalar alone, before the shift $\delta H_k$.}\label{figure4}
\end{figure}

\Cref{figure4} separates the leading second-order residual into its two final states for the packet of \cref{table2}. The first cutoff $\chi$ is one on $1\le|t|\le2B+8$ with lower and upper tapers $0.5$ and $1$. The second cutoff $\chi_2$ is one on $[1.5,B+d_2]$ with tapers $0.5$, and $d_2=0.2,1,3$. The two-graviton amplitude, divided by $Be^{\pi B}$, reaches $0.0239$ at $B=128$ for each $d_2$. The three values agree to $1.5\%$ at $B=8$ and to $0.03\%$ from $B=32$. The limit $0.02386$ follows separately from the leading part of \eqref{e5.29} for soft gravitons,
\begin{equation}
H^{(2)}_k(r_1,r_2)\simeq\frac{B^2}{\Pi(r_1)\Pi(r_2)}\Big\{\chi_2(r_2)\big[1-\tfrac12\chi_2(r_1)\big]\chi(r_1)+\chi_2(r_1)\big[1-\tfrac12\chi_2(r_2)\big]\chi(r_2)\Big\}.
\label{eq:soft-pair}
\end{equation}

The one-particle amplitude ranges from $0.053$ to $1.02$ at $B=128$ and is removed by the shift that follows \eqref{eq:zk}. Both approach constants, which confirms the factor $B$ in \eqref{e5.35}. The two-graviton constant depends strongly on the infrared cutoff. At $B=32$ and $d_2=1$ it takes the values $0.42$, $0.024$ and $1.6\times10^{-4}$ when the lower plateau edge of $\chi$ is $0.5$, $1$ and $2$, with the lower edge of $\chi_2$ and both lower tapers scaled in proportion. The rate and the leading coefficient $6/\pi$ do not change.

\textbf{Finite central charge at second order.} We contract the currents of \eqref{e5.30} exactly, with \eqref{eq:sugawara} for the stress tensors and the shift $\delta H_k$ included. The final states contain five, three or one right-moving currents, and the squared norm is a quadratic polynomial in $1/c$. The same contractions, evaluated with random kernels on a finite set of modes, agree with the norm built from creation operators in Fock space at $c=1,2,3,4$ to thirteen digits. The last column of \cref{table1} gives the coefficient of $1/c$ relative to the leading term $\mathcal N_0$. It grows as $b^2$ and equals $603\,b^2$ at $b=32$. The coefficient of $1/c^2$ ranges from about $1.56$ to $2.20$ times $10^6\,b^2$ over the same depths.

The large $1/c$ term comes from the state with a scalar and one graviton, reached when the two emitted gravitons merge or one of them merges with the scalar. Its norm scales as $B^2e^{\pi B}/c^2$. This is smaller than \eqref{e5.35} by $B/\sqrt c$, the factor that each stress insertion adds, so finite $c$ adds to the second dressing a state of the size expected at third order. Its effect is negligible for $c\gg600\,B^2$, which holds at large $c$ for every depth $B=O(\ln c)$.

\begin{figure}[htbp]
\centering
\includegraphics[width=\linewidth]{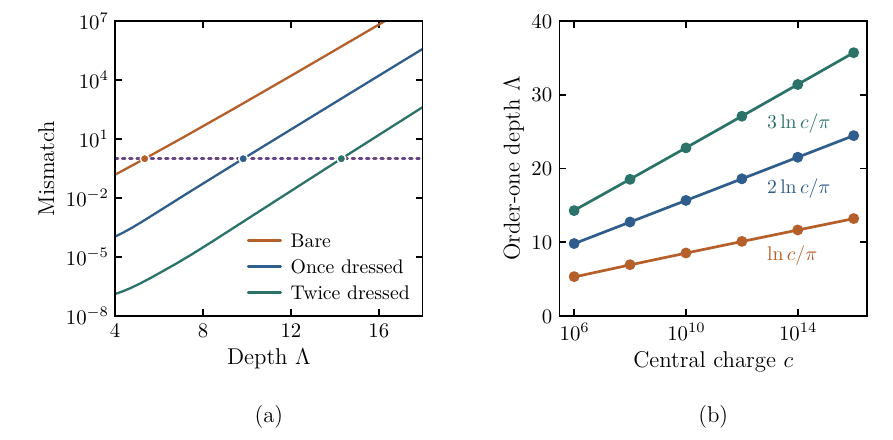}
\caption{Computed walls for the packet of \cref{table2}, with lower plateau edge $1$ and $d_2=1$. (a) Mismatch at $c=10^6$. Points mark where it reaches one. (b) The depth of this crossing against $c$. Circles use the full packet amplitudes, lines the rates \eqref{eq:summary} with their large-depth coefficients.}\label{figure5}
\end{figure}

\textbf{How far the wall moves.} The three packet amplitudes together give the depth at which the two representatives disagree at order one. We take the incoming packet $g_B$, work at leading order in $1/c$, and remove the one-particle term at second order by the shift $\delta H_k$. \Cref{figure5}(a) shows the mismatch at $c=10^6$, that is $N\sim10^3$. It reaches one at $\Lambda=5.34$, $9.83$ and $14.30$ for the bare, once-dressed and twice-dressed modes. Each dressing adds about $4.5$ to the depth, close to $\ln c/\pi=4.40$. These depths are for a lower plateau edge $1$. Edges $0.5$ and $2$, with the same proportional scaling as above, give $(8.92,12.58)$ and $(11.43,17.16)$ for the dressed modes, so the $O(1)$ terms in \eqref{e7.1} are sizeable at this $c$. The order of the walls does not change. At $\Lambda=9.83$, where the once-dressed mode fails, the bare mismatch is $650$ and the twice-dressed one is $6\times10^{-4}$. The correction to the bulk mode created on the vacuum is still below $0.02$ at the last crossing.

The finite-$c$ terms, computed for the same packets, raise the once-dressed amplitude by $0.08\%$ and the twice-dressed one by $1.3\%$ at their crossings. The corresponding depths decrease by $0.0005$ and $0.008$, so the three walls are well separated at $c=10^6$ with all $1/c$ corrections included.

\Cref{figure5}(b) repeats this for $c$ up to $10^{16}$, where the depths are $13.21$, $24.47$ and $35.72$. The large-depth amplitudes with the coefficients $0.64764$, $0.20369$ and $0.02386$ reproduce every computed depth to better than $1\%$. The steps $1:2:3$ in units of $\ln c/\pi$ are therefore visible well before the asymptotic regime.

\section{Reconstruction thresholds and open questions}\label{s7}

\begin{figure}[htbp]
\centering
\includegraphics{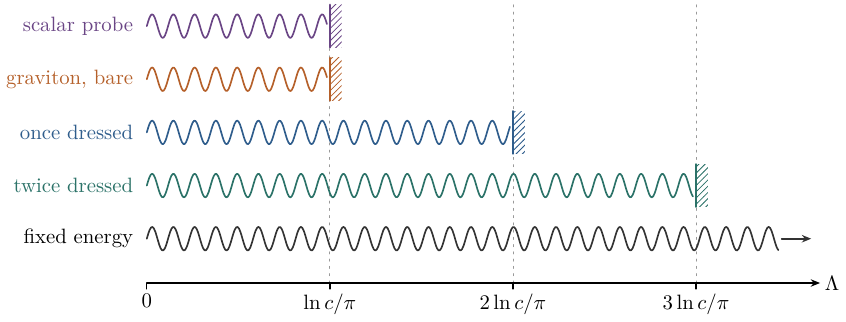}
\caption{Depth at which the wedge and cone representatives disagree at order one (hatched walls), at leading logarithmic order with $c\sim N^2$. The graviton walls are for energies that follow the deficit. Gravitons of fixed energy meet none at logarithmic depth.}\label{fig:walls}
\end{figure}

\Cref{fig:walls} summarizes the thresholds. Gravitons of fixed energy supply only part of the missing chiral momentum, so at any depth the mismatch stays of order $c^{-1/2}$ up to powers of $B$.

When the band follows the deficit and $B=O(\ln c)$, each added stress insertion multiplies the broad-band error by a factor of order $B/\sqrt c$. The scalar--graviton vertex supplies the power of $B$, each graviton costs $c^{-1/2}$, and the tunnelling factor $e^{\pi B}$ is the same at every order calculated here. The state that finite $c$ adds to the twice-dressed response is smaller in norm by the same factor (\cref{s6.5}). For $\Delta=2$ the order-one depths are
\begin{equation}
\begin{aligned}
 \pi\Lambda_{\rm crit}^{(0)}&=\ln c+2\ln\ln c+O(1),\\
 \pi\Lambda_{\rm crit}^{(1)}&=2\ln c+O(1),\\
 \pi\Lambda_{\rm crit}^{(2)}&=3\ln c-2\ln\ln c+O(1).
 \end{aligned}
\label{e7.1}
\end{equation}
\Cref{figure5} shows these depths at finite $c$. We conjecture that $\|D^{(n)}\|\asymp B^{n-h}e^{\pi B}c^{-(n+1)/2}$ at every order, that is, $\pi\Lambda^{(n)}_{\rm crit}=(n+1)\ln c-2(n-h)\ln\ln c+O(1)$. \Cref{s5} derives this for $n\le2$ at $h=1$. The Jacobi identity \eqref{eq:jacobi} is the natural route to consistent kernels at higher order. The growth of the coefficients with $n$, which decides whether the series moves the wall beyond any multiple of $\ln c$, is open.

These depths measure the disagreement of two explicit boundary operators, and three problems follow from them. The first is optimality. Equation \eqref{e4.3} gives the smallest error over all operators on $A$ for a complementary unitary, and its value for the dressed cone operator in the stress channel determines how close the dressed wedge operator comes to the optimum. The same comparison with an independently fixed gauge-invariant bulk operator is open. The second is the soft sector. Extending the band to zero frequency makes the emission of soft gravitons from the cloud diverge, and a prescription for soft boundary gravitons is required. The third is the scalar channel. For probes with $C_{\mathcal{OOO}}\ne0$ the wall stays at $\Lambda\simeq(2/\pi)\ln N$, and moving it requires corrections built from the scalar cubic coupling.

\section{Conclusion}\label{s8}

In the graviton channel, the logarithmic wall of AdS-Rindler reconstruction depends on the operator chosen to represent the mode. A boundary graviton detects a deep mode by supplying its missing chiral momentum, and the linear representative responds with the full tunnelling factor. Products of the scalar with stress tensors in the same region cancel this response. The gravitational cloud then releases soft gravitons, one after the first dressing and two after the second, and these set the remaining error. For a scalar of dimension two, each dressing moves the wall deeper by $(2/\pi)\ln N$. In the free-current model the three walls are well separated already at $c=10^6$.

In the graviton channel, dressing thus extends explicit reconstruction to modes with a larger missing momentum at fixed boundary region. The dressing series at high order determines whether this extension stops at a fixed multiple of $\ln c$. A treatment of zero-frequency gravitons and a dressing built from the scalar cubic coupling are the next steps toward a complete finite-$N$ operator.

\acknowledgments

The authors used ChatGPT (OpenAI) and Claude (Anthropic) for language polishing and manuscript editing, and to assist in writing scripts for the numerical verification of the derivations. The authors reviewed and verified all outputs and take full responsibility for the content of this work.

\bibliographystyle{JHEP}
\bibliography{references}
\end{document}